\documentclass[manuscript,screen,review=false]{acmart}
\AtBeginDocument{%
  }

\setcopyright{acmlicensed}
\copyrightyear{2018}
\acmYear{2018}
\acmDOI{XXXXXXX.XXXXXXX}
\acmConference[Conference acronym 'XX]{Make sure to enter the correct
  conference title from your rights confirmation email}{June 03--05,
  2018}{Woodstock, NY}
\acmISBN{978-1-4503-XXXX-X/2018/06}

\usepackage{enumitem}

\usepackage{booktabs}
\usepackage{tabularx}
\usepackage{makecell}
\usepackage{array}
\usepackage{float}
\usepackage{graphicx}
\usepackage{placeins}
\usepackage{cleveref}
\usepackage{subcaption}
\usepackage{tikz}
\usetikzlibrary{arrows.meta, positioning, fit, backgrounds}
\usepackage{listings}
\usepackage{enumitem}
\lstdefinestyle{promptstyle}{%
  basicstyle=\footnotesize\ttfamily,
  breaklines=true,
  breakindent=1.5em,
  columns=fullflexible,
  keepspaces=true,
  showstringspaces=false,
  xleftmargin=1em,
  xrightmargin=0.5em,
  backgroundcolor=\color{gray!9},
  frame=single,
  framerule=0.4pt,
  rulecolor=\color{gray!45},
  framesep=6pt,
  aboveskip=0.9em,
  belowskip=0.9em,
  postbreak=\mbox{$\hookrightarrow$}\space,
  literate={—}{{--}}1 {’}{{'}}1 {‘}{{`}}1 {“}{{\textquotedblleft}}1 {”}{{\textquotedblright}}1
}

\newcolumntype{Y}{>{\raggedright\arraybackslash}X}

\newcommand{\quoteinline}[1]{\textit{``#1''}}

\begin{document}

\title[Exploring AI-Mediated Bi-Directional Assistance for Online Sharing Activities]{Exploring AI-Mediated Bi-Directional Assistance for Online Sharing Activities}

\author{Zeyu Wang}
\authornote{Equal contribution.}
\email{wang-zy23@mails.tsinghua.edu.cn}
\affiliation{%
  \institution{Department of Computer Science and Technology, Tsinghua University}
  \city{Beijing}
  \country{China}
}

\author{Jose Manuel Davila Mancilla}
\authornotemark[1]
\affiliation{%
  \institution{Department of Computer Science and Technology, Tsinghua University}
  \city{Beijing}
  \country{China}
}

\author{Leyi Zhang}
\affiliation{%
  \institution{Department of Computer Science and Technology, Tsinghua University}
  \city{Beijing}
  \country{China}
}

\author{Ziyu Tang}
\affiliation{%
  \institution{Department of Computer Science and Technology, Tsinghua University}
  \city{Beijing}
  \country{China}
}

\author{Yuanchun Shi}
\email{chunyu@tsinghua.edu.cn}
\affiliation{%
  \institution{Department of Computer Science and Technology, Tsinghua University}
  \city{Beijing}
  \country{China}
}

\author{Yuntao Wang}
\affiliation{%
  \institution{Department of Computer Science and Technology, Tsinghua University}
  \city{Beijing}
  \country{China}
}

\renewcommand{\shortauthors}{Trovato et al.}

\begin{abstract}
Online sharing helps people exchange and maintain social connections. Yet how people envision and experience AI support across the sharing process remains unclear. We explore bi-directional AI assistance that supports both sharers and recipients throughout a sharing episode. Design-workbook interviews with 19 participants informed the design and implementation of two prototypes: one for work-related sharing in Slack and the other for everyday mobile sharing. We deployed the Slack prototype with 11 participants for six days and the mobile prototype with five dyads for four days. We jointly analyzed interview data from both studies. Our findings characterize expectations, experiences, and perceived or anticipated impacts of AI-assisted sharing. Recipients were more receptive to AI-drafted sharing messages than to AI-drafted replies: shared content and the act of sharing could signal an interest in interacting, whereas subsequent replies were expected to demonstrate personal engagement and convey the responder’s own views or reactions. Our work informs the design of sharing agents that lower barriers to participation while preserving the human involvement that gives sharing its social meaning.
\end{abstract}


\keywords{Do, Not, Use, This, Code, Put, the, Correct, Terms, for,
  Your, Paper}
\begin{teaserfigure}
 \includegraphics[width=\textwidth]{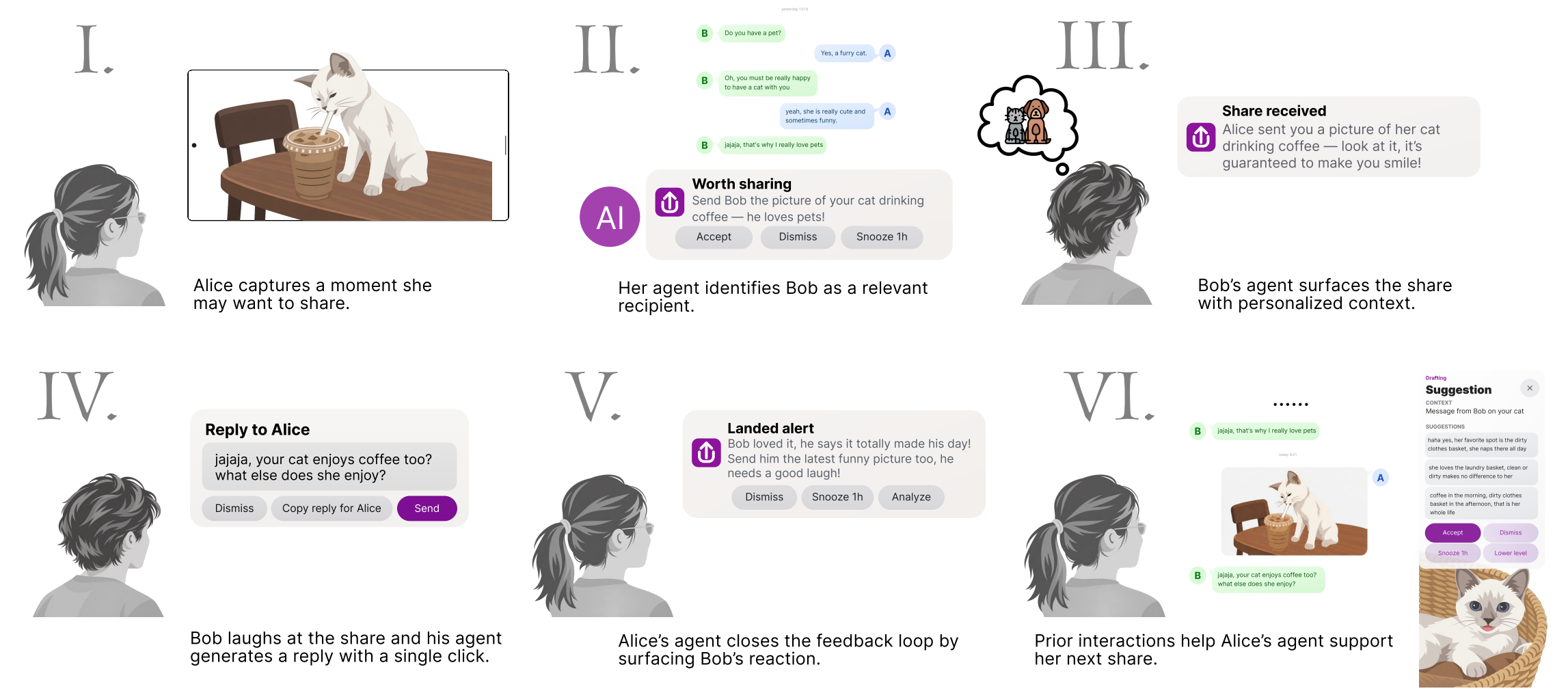}
  \caption{Illustration of how a \textbf{bi-directional sharing agent} could supports both the sharer and the recipient throughout an online sharing episode. The top row depicts Alice capturing a moment worth sharing (her cat drinking coffee) and her agent identifying Bob as a relevant recipient from their chat history (\textbf{Notice}), suggesting she send him the photo and Alice decided to share (\textbf{Decision}). The share is then surfaced on Bob's side by his own agent, which adds personalized context for why it is worth his attention (\textbf{Receive}). The lower section depicts the recipient side of the loop: Bob's agent helps him draft a reply that keeps the conversation going, and Alice's agent later relays his reaction back to her, closing the feedback loop (\textbf{Feedback}). Prior interactions accumulate so that the agent can support Alice's next share, suggesting replies grounded in details from her history (such as where her cat likes to nap). This figure highlights AI support spanning the full sharing process: noticing an opportunity, deciding how to share, receiving and responding, and following up on feedback.}
  \Description{Six-panel illustration of a sharing agent assisting two users, Alice and Bob. Panel I: Alice views a photo of her cat drinking iced coffee. Panel II: Alice's agent suggests sending the photo to Bob, based on their chat history about pets, with options to accept, dismiss, or snooze. Panel III: Bob's agent surfaces the received share with a note that it is guaranteed to make him smile. Panel IV: Bob's agent suggests a playful reply asking what else the cat enjoys. Panel V: Alice's agent alerts her that Bob loved the photo. Panel VI: the agent drafts suggestions for Alice's next share, drawing on prior interactions such as her cat's favorite napping spot. This teaser figure illustrates the concept of a sharing agent, rather than providing an exact representation of the features evaluated in our study.}
  \label{fig:teaser}
\end{teaserfigure}

\received{20 February 2007}
\received[revised]{12 March 2009}
\received[accepted]{5 June 2009}

\maketitle

\section{Introduction}

AI assistance is extending beyond individual tasks into interpersonal and group activities, including conflict resolution~\cite{chen2026aiming, fu2025should, shaikh2024rehearsal}, negotiation support~\cite{pmlr-v235-bianchi24a, parmar2026overload}, and group work collaboration~\cite{xu2026ai, chen2025maintaining, houtti2025observe}. Within this broader landscape, we focus on online sharing, a common social practice through which people exchange information and experiences. A sharing episode can unfold from noticing a content worth sharing, through deciding how to share it, to engaging with recipients' responses~\cite{andalibi2017sensitive, derlega_self-disclosure_1993, omarzu2000ddm, chaudoir2010dpm}. Such exchanges may convey useful information, express personal interests, or open a conversation. We therefore seek to understand the role of AI support throughout the sharing process.

However, previous works provide only a partial understanding of AI support throughout the sharing process. One topic is AI-mediated communication (AIMC)~\cite{hancock2020aimc, fu2024selfperception, mieczkowski2021smartreply}, which involves AI generating or modifying content on behalf of a communicator. Prior work has examined AI's impact on what people communicate and how they express themselves, as well as how AI involvement influences the way communicators are understood and evaluated by others~\cite{schilke2025disclosure, andalibi2020disclosure, sahebi2026penalty, mieczkowski2021smartreply}. Beyond assisting message production, social delegation explores how personalized AI agents can represent users and act on their behalf in social interactions~\cite{liu2026clones, aidelegates2024}. Such work examines how people balance the convenience of social delegation with concerns about how agents represent them to others. Yet it remains unclear how people use AI support across a sharing episode and how this involvement affects their experience of sharing. 


In this work, we focus on a bi-directional sharing agent for online sharing through one-to-one chats, group chats, and social media posts. By bi-directional, we mean that the agent provides AI support for both sharers and recipients throughout the sharing process. Informed by prior work on sharing~\cite{omarzu2000ddm, chaudoir2010dpm}, we frame our exploration around four stages: identifying opportunities to share (Notice), deciding whether and how to share (Decision), following up on responses to one's sharing (Feedback), and receiving and responding to others' shared content (Receiving). Figure~\ref{fig:teaser} shows an example use case of sharing agent's support through all four stages within one sharing episode. We ask three research questions:
\begin{enumerate}[
    label=\textbf{RQ\arabic*:},
    leftmargin=*,
    itemsep=0.4em
]
    \item How do people envision AI supporting the sharing process?
    
    \item How do people use and experience AI support when sharing with others online?
    
    \item How do people perceive or anticipate AI support affecting their sharing practices and social interactions?
\end{enumerate}

To address these questions, we conducted two studies. In Study 1 ($n=19$), we conducted interviews using a design workbook presenting 13 potential AI functions to explore participants' expectations of AI support in different sharing contexts. The findings informed the design of two Sharing Agent prototypes and the subsequent deployment study. One prototype supports work-related sharing in Slack channels, with a Chrome extension that identifies content worth sharing and helps draft posts as users browse the web. The other prototype is an Android application that supports everyday sharing across messaging apps, using accessibility API to access on-screen content. In Study 2, we deployed these prototypes as research probes for six days with 11 participants and four days with five pairs (n=10), respectively. Both deployments included onboarding and offboarding interviews, with the latter grounded in participants' recorded sharing episodes. We jointly analyzed interview data from both studies.

Through two coding cycles, we developed themes addressing the three research questions. Participants envisioned support across the sharing process while emphasizing control over sharing decisions and meaningful personal involvement. They valued drafting and proactive assistance for reducing effort and encouraging interaction, but also described pressure, disrupted conversations, and diminished social connection. Our discussion highlights two asymmetries in perceptions of AI assistance. First, senders valued reduced effort, whereas recipients could interpret it as reduced personal investment. Second, recipients were more receptive to AI-drafted sharing messages than to AI-drafted replies. We interpret this difference in terms of the social cues available at each stage: shared content and the act of sharing could signal an interest in interacting, whereas replies were expected to convey personal engagement and the responder’s own views or reactions. We further discuss the boundaries and timing of proactive assistance, as well as how perceived human involvement shapes expectations around AI disclosure.

Our contributions are threefold:
\begin{itemize}
\item Empirical insights into how people envision, use, and experience AI support for sharing, including perceived changes in sharing practices and social interactions.
\item A design exploration of bi-directional sharing agents, realized through two prototypes for work-related group sharing and everyday mobile sharing.
\item Design implications for supporting both sharers and recipients throughout the sharing process, grounded in participants' expectations and experiences across both studies.
\end{itemize}

\section{Related Works}
\subsection{Online Sharing as a Social and Multi-Stage Practice}
\label{sec:sharing-practice}

Online sharing is a social practice through which people build and maintain relationships. As a widely studied sharing type, research on self-disclosure~\cite{derlega_self-disclosure_1993} offers a way to understand how such exchanges unfold across stages. We draw on Disclosure Decision Model~\cite{omarzu2000ddm} to distinguish what prompts disclosure from the decision to share, and on the Disclosure Processes Model~\cite{chaudoir2010dpm} to connect recipient reactions with disclosure outcomes and future disclosure. The Tripartite Self-Disclosure Decision Model~\cite{ostendorf2022tsdd} also similarly addresses outcomes and feedback. These models inform two choices in our framing. First, the role of recipient reactions leads us to examine sharing from both sides, thus including \textit{Receiving} as a distinct stage for understanding how recipients engage with shared content. Second, we adapt the models' distinctions to everyday online sharing: an opportunity to share becomes apparent (\textit{Notice}), the person decides whether and how to share (\textit{Decision}), and they follow up on others' responses (\textit{Feedback}).

Prior work on online sharing has examined both user practices and opportunities for technological support at different stages.
On \textit{Notice}, opportunities to share can arise from others' disclosures and awareness campaigns~\cite{andalibi2018announcing}, as well as chatbot questions that invite personal disclosure~\cite{jiang2026scaffolded}.
On \textit{Decision}, studies examine audience considerations in deciding whether to share~\cite{marwick2011imagined,sleeper2013post,andalibi2020disclosure}, as well as choices about how and with whom to share AI-generated personal stories~\cite{niu2026creating}. Support can also span \textit{Notice} and \textit{Decision}: EmotiV explores automatic emotion sharing through facial expression recognition during online co-watching~\cite{zhang2026emotiv}.
On \textit{Feedback}, users adjust subsequent posts based on audience feedback~\cite{marwick2011imagined} or delete posts and apologize after causing offense~\cite{wang2011regret}. People also envision AI assistance for interpreting recipients' reactions and adjusting their disclosures accordingly~\cite{tsai2026dating}.
On \textit{Receiving}, studies examine emotional support and reciprocal self-disclosure in responses to sensitive disclosures~\cite{andalibi2017sensitive}, as well as chatbot guidance for providing supportive responses~\cite{jiang2026scaffolded}.

\citet{chow2025watercooler} offer a closely related design exploration of self-disclosure among work colleagues, using speculative concepts that include AI assistants. Their findings highlight how disclosure support should adapt as colleague relationships develop. Our work examines AI support for everyday sharing of both personal experiences and encountered content. Combining design exploration and field deployments, we investigate how this assistance is used and perceived across our four stages from both sharers' and recipients' perspectives.

\subsection{AI Roles in Interpersonal Sharing-Related Interactions}

In this section, we revisit two related AI roles that have been widely researched in interpersonal interactions: systems that help people produce messages, and personalized agents that act on people's behalf in social interactions. These roles inform the kinds of AI support we explore for online sharing.

\subsubsection{AI-Mediated Communication (AIMC) and Message Co-Production}

Research on computer-mediated communication (CMC) examines how people interact and form relationships through technology~\cite{walther1992sip}. \citet{hancock2020aimc} define AI-mediated communication (AIMC) as interpersonal communication in which an intelligent agent operates on a communicator’s behalf, modifying, augmenting, or generating messages.

AI tools support message composition in several ways. Smart replies offer short, selectable responses with billions used daily~\cite{mieczkowski2021smartreply}, and experiments have shown that it can increase communication speed and the use of positive language~\cite{hohenstein2023consequences}. People also revise messages with general-purpose tools such as ChatGPT~\cite{achiam2023gpt}, reporting greater confidence and willingness to communicate, particularly in formal, high-stakes exchanges~\cite{fu2024selfperception}. \citet{chen2025collabentry} combines screen content with sensed context, such as location and activity, to suggest text with less manual input. In supportive communication, an embedded chatbot supported drafting, with informational and emotional support in the resulting messages associated with higher perceived helpfulness~\cite{meng2025support}. 


These benefits coexist with negative reactions to perceived AI involvement. The \textit{AI penalty} describes how disclosed or suspected AI use can reduce perceived trustworthiness, authenticity, and cooperativeness~\cite{hohenstein2023consequences,schilke2025disclosure,sahebi2026penalty}. The \textit{Replicant Effect} highlights the role of mixed settings: people trust communicators believed to use AI less when human- and AI-written content appear together~\cite{jakesch2019ai}, with a similar pattern observed in avatar-mediated video communication~\cite{navajas2026video}. Disclosure lets recipients consider AI involvement when evaluating messages and their senders. People expect such transparency, yet meeting this expectation can undermine trust in communicators and their messages, creating an \textit{AI-disclosure paradox}~\cite{schilke2025disclosure,sahebi2026penalty}.


Prior AIMC research primarily examines the agent’s role centers on producing or altering messages, as well as how people receive these messages. In this work, we examine sharing across stages and taking a sharing episode as the unit of analysis. Some of our findings echo AIMC concerns about authenticity and interpersonal judgments, while reactions to AI-style message differ between sharing initiation and subsequent interaction.




\subsubsection{Personalized AI Agents for Social Delegation} Social delegation is defined as entrusting an AI agent to represent a person in interactions with others~\cite{liu2026clones,hwang2024voice}.

Research has explored this idea through conversational delegates that pursue users' social goals~\cite{aidelegates2024} and social media clones that use personal data to generate posts and interact on users' behalf~\cite{liu2026clones}. Related work on generative ghosts extends personal representation to interactions after death~\cite{morris2025ghosts}. Alongside these possibilities, studies have examined the boundaries people place on delegation. Broader research on task delegability found a preference for retaining human leadership over full automation~\cite{lubars2019delegability}. In social settings, users envisioned convenience and comfort but raised concerns about authenticity and reciprocity, favoring task-oriented uses over social ones~\cite{liu2026clones}. Research on representation through generative speech similarly identified recurring personal conversation as a boundary where people were reluctant to be represented by agents~\cite{hwang2024voice}. These boundaries also concern what agents may disclose: delegates must balance privacy protection with deliberate self-disclosure to achieve social goals~\cite{aidelegates2024}, while acceptable disclosure varies according to whether people are senders, subjects, or recipients~\cite{guo2025notmyagent}.

Social delegation foregrounds the agent as a person's representative in interaction. Our work instead centers on agents supporting people's own participation in sharing, assisting both sharers and recipients across a sharing episode. Although individual actions may be delegated, our focus is on how assistance fits into this ongoing human activity. The two perspectives share concerns about what people entrust to AI and how its involvement affects privacy, authenticity, and reciprocity.

\section{Study 1: Envisioning AI Support Across the Sharing Process}

\begin{figure}
    \centering
    \includegraphics[width=\linewidth]{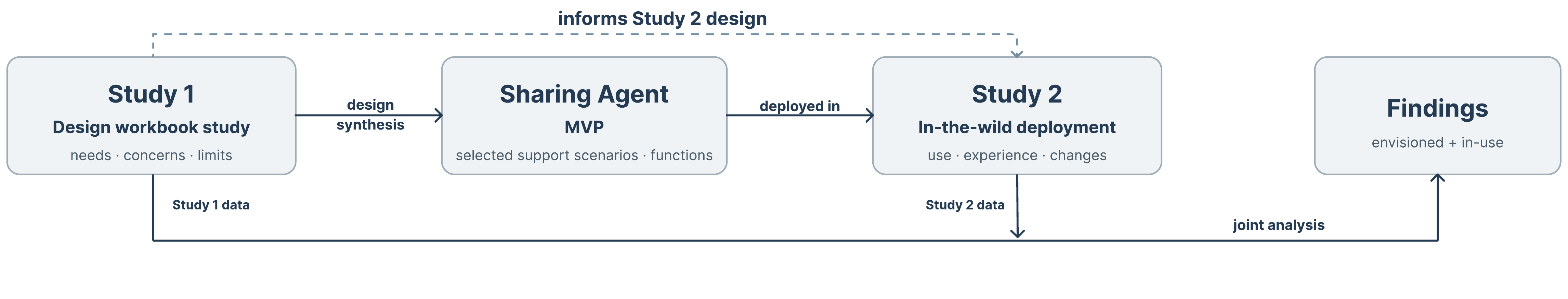}
    \caption{User Study Overview.}
    \label{fig:study-overview}
\end{figure}

We conducted two user studies to understand how people envision and experience AI support across the online sharing process (Figure~\ref{fig:study-overview}). Study~1 used a design-workbook as interview guidance to explore participants' expectations, concerns, desired functions, and acceptable boundaries for AI involvement in sharing. A design-oriented analysis of Study 1 informed both the selection of sharing scenarios and support functions for the Sharing Agent prototypes and the design of Study 2. In Study 2, we deployed these prototypes in work-sharing and everyday-sharing contexts to examine how participants used and experienced AI support, and what short-term changes they perceived in their sharing practices and social interactions.

Beyond informing subsequent design, Study 1 also contributed to the paper's main findings. We jointly analyzed interview data from both studies, bringing together participants' envisioned support in Study 1 and their experiences of actual use in Study 2. We report the Study 1 insights that informed subsequent design in this section, and present the joint findings in Section~\ref{sec:findings}.

\subsection{Study Protocol}
\subsubsection{Participants}

We recruited participants through a local university platform and local public social media using a questionnaire. The questionnaire covered demographic information, AI familiarity, preferences for AI autonomy, personality traits (Ten-Item Personality Inventory, TIPI~\cite{gosling2003tipi}), privacy attitudes (the Control subscale of the Internet Users' Information Privacy Concerns scale, IUIPC~\cite{malhotra2004iuipc}), and sharing practices; Appendix~\ref{app:survey} reproduces the full questionnaire. Based on the responses, we selected 19 participants with everyday digital sharing experience from a pool of 204 candidates, seeking diversity in backgrounds and perspectives. We compensated each participant \$30 for their participation in the study. Table~\ref{tab:study1-participant} summarizes participants' demographic. 

\begin{table}[!htbp]
\centering
\footnotesize
\renewcommand{\arraystretch}{1.08}

\begin{tabularx}{\textwidth}{@{}l l l l l l l l l l@{}}
\toprule
Subject
& Gender
& Age
& Nationality
& Education
& \makecell[l]{Student Status}
& \makecell[l]{AI Familiarity}
& \makecell[l]{Sharing Tier}
& \makecell[c]{Privacy\\vs Utility}
& \makecell[c]{Autonomy\\Quartile} \\
\midrule

S1-1
& Male & 20 & China & Bachelor's 
& Student & High (4--5) & Medium & 3 & Q1 \\

S1-2
& Female & 20 & China &Bachelor's
& Student & Medium (3) & Medium & 3 & Q1 \\

S1-3
& Female & 25 & China &Doctoral
& Student & High (4--5) & Medium & 5 & Q4 \\

S1-4
& Male & 35 & China & Bachelor's
& Non-student & High (4--5) & Medium & 1 & Q1 \\

S1-5
& Male & 28 & China & Bachelor's
& Non-student & Low (0--2) & High & 4 & Q3 \\

S1-6
& Female & 29 & China & Associate/Preparatory
& Non-student & Medium (3) & Low & 4 & Q4 \\

S1-7
& Female & 23 & China & Bachelor's
& Student & Medium (3) & High & 3 & Q4 \\

S1-8
& Male & 26 & China & Master's
& Non-student & High (4--5) & High & 3 & Q2 \\

S1-9
& Female & 19 & China & Bachelor's
& Student & High (4--5) & Medium & 4 & Q3 \\

S1-10
& Female & 21 & China & Bachelor's
& Student & High (4--5) & High & 2 & Q4 \\

S1-11
& Male & 34 & China & High school or below
& Non-student & High (4--5) & High & 1 & Q2 \\

S1-12
& Male & 24 & China & Master's
& Student & High (4--5) & Medium & 3 & Q3 \\

S1-13
& Female & 22 & China & Bachelor's
& Student & Low (0--2) & Low & 4 & Q3 \\

S1-14 
& Male & 23 & Italy & Master's 
& Non-student & High (5) & Medium & 4 & Q4 \\

S1-15 
& Female & 19 & Mexico & Associate/preparatory
& Student & Low (2) & High & 1 & Q1 \\

S1-16 
& Female & 22 & Mexico & High school or below 
& Student & High (5) & Medium & 4 & Q4 \\

S1-17 
& Female & 26 & Russia & Master's 
& Student & Medium (3) & Medium & 3 & Q1 \\

S1-18 
& Female & 21 & Mexico & High school or below 
& Student & Low (2) & Medium & 1 & Q1 \\

S1-19 
& Male & 23 & America & Master's 
& Student & Medium (3) & Medium & 5 & Q1 \\

\bottomrule
\end{tabularx}

\caption{Summary of participant demographics in Study~1. In the ``Privacy vs. Utility''~\cite{gosling2003tipi, malhotra2004iuipc} column, higher scores indicate a stronger emphasis on privacy relative to utility. In the ``Autonomy Quartile'' column, higher quartiles indicate a greater tendency toward self-reliance.}
\label{tab:study1-participant}
\end{table}

\subsubsection{Design Workbook}

\begin{table}[!htbp]
\centering
\small
\renewcommand{\arraystretch}{1.2}
\begin{tabularx}{\linewidth}{
    >{\raggedright\arraybackslash}p{1.5cm}
    >{\centering\arraybackslash}p{0.8cm}
    >{\raggedright\arraybackslash}X
}
\toprule
\textbf{Stage} & \textbf{ID} & \textbf{Proposed function or phenomenon} \\
\midrule

Notice 
& N1 
& Flag things worth sharing. \\

Notice 
& N2 
& Nudge a cold relationship. \\

Decision 
& D1 
& Conduct a risk check before sending. \\

Decision 
& D2 
& Suggest an appropriate audience or framing. \\

Decision 
& D3 
& Assist with drafting the content. \\

Decision 
& D4 
& Automatically send content within user-defined limits or goals, e.g., through an Apple Watch. \\

Feedback 
& F1 
& Proactively monitor how the shared content is received and alert the user when necessary. \\

Feedback 
& F2 
& Reactively analyze feedback according to the user's needs. \\

Feedback 
& F3 
& Suggest or draft responses to received feedback. \\

Feedback 
& F4 
& Automatically handle follow-up interactions within user-defined limits or goals. \\

Receiving 
& R1 
& Automatically manage notifications and updates within user-defined limits or goals. \\

Receiving 
& R2 
& Suggest or draft feedback for the user to provide. \\

A2A 
& A2A 
& The user's assistant shares information directly with another person's assistant. \\

\bottomrule
\end{tabularx}
\caption{Proposed AI-agent functions and the A2A phenomenon across four stages of sharing}
\label{tab:study1-workbook-functions}
\end{table}

\begin{figure}[H]
    \centering
    \begin{subfigure}[b]{0.48\textwidth}
        \centering
        \includegraphics[width=\linewidth]{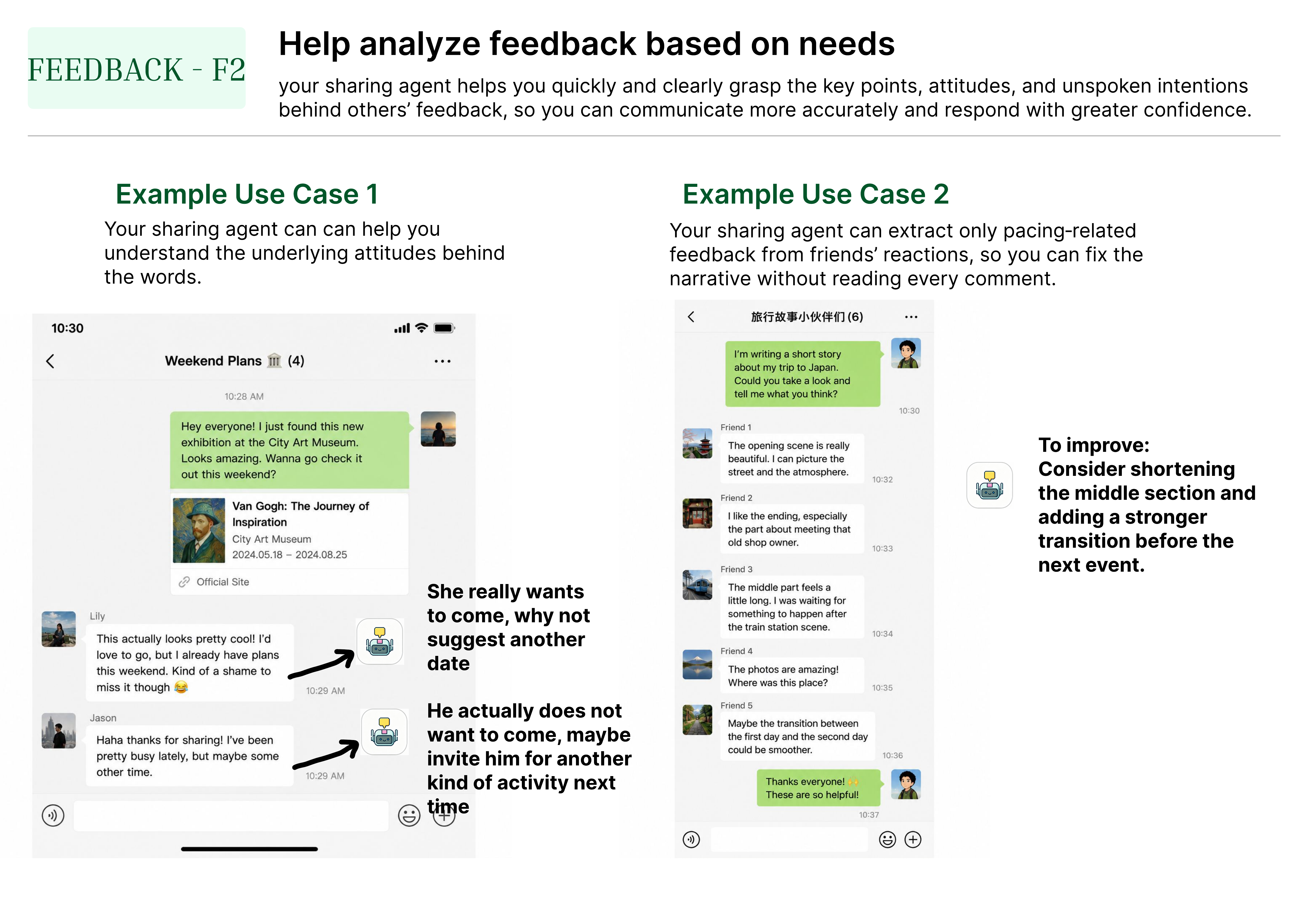}
        \caption{Workbook page of \textit{F2}}
        \label{fig:study1-workbook-F3}
    \end{subfigure}
    \hfill
    \begin{subfigure}[b]{0.48\textwidth}
        \centering
        \includegraphics[width=\linewidth]{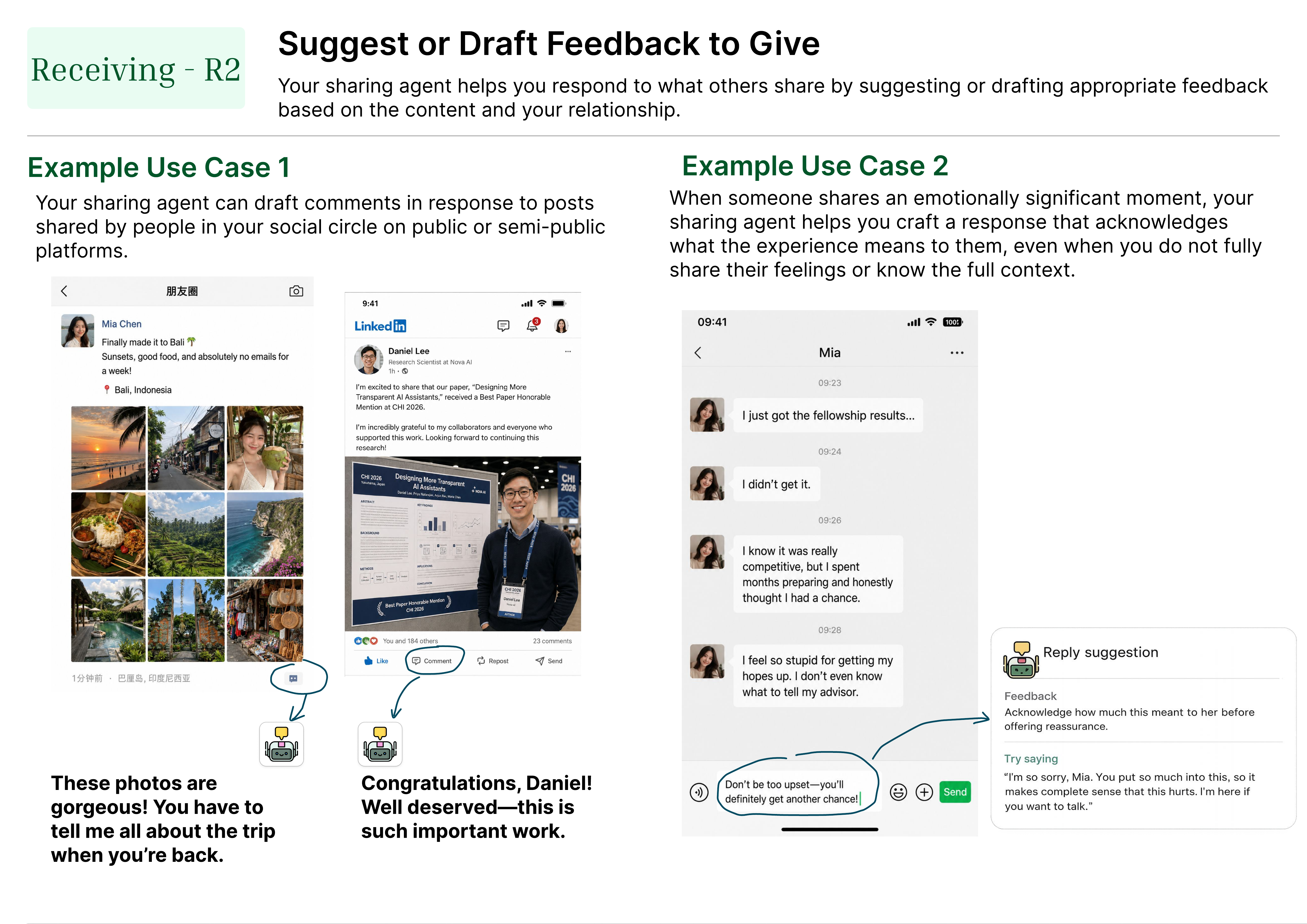}
        \caption{Workbook page of \textit{R2}}
        \label{fig:study1-workbook-R2}
    \end{subfigure}
    \caption{Example pages of the workbook}
    \label{fig:study1-workbook}
\end{figure}

We developed a design workbook to help participants envision how an AI agent might participate in everyday sharing. We focused on four stages of the sharing process: \textit{Notice}, \textit{Decision}, \textit{Feedback}, and \textit{Receiving}. Across these stages, we envisioned 12 potential AI-agent functions. When both parties in a sharing interaction use agents to act on their behalf, sharing may occur directly between their agents. We therefore included an agent-to-agent (A2A) scenario to explore participants' perceptions of such interactions. Taken together, these formed 13 design concepts included in the workbook (Table~\ref{tab:study1-workbook-functions}). For each concept, we created a workbook page with a brief explanation and realistic examples illustrating how it might work in everyday sharing scenarios (Figure~\ref{fig:study1-workbook}).

\subsubsection{User Study Pipeline}
\begin{figure}[H]
    \centering
    \begin{subfigure}[b]{0.28\textwidth}
        \centering
        \includegraphics[width=\linewidth]{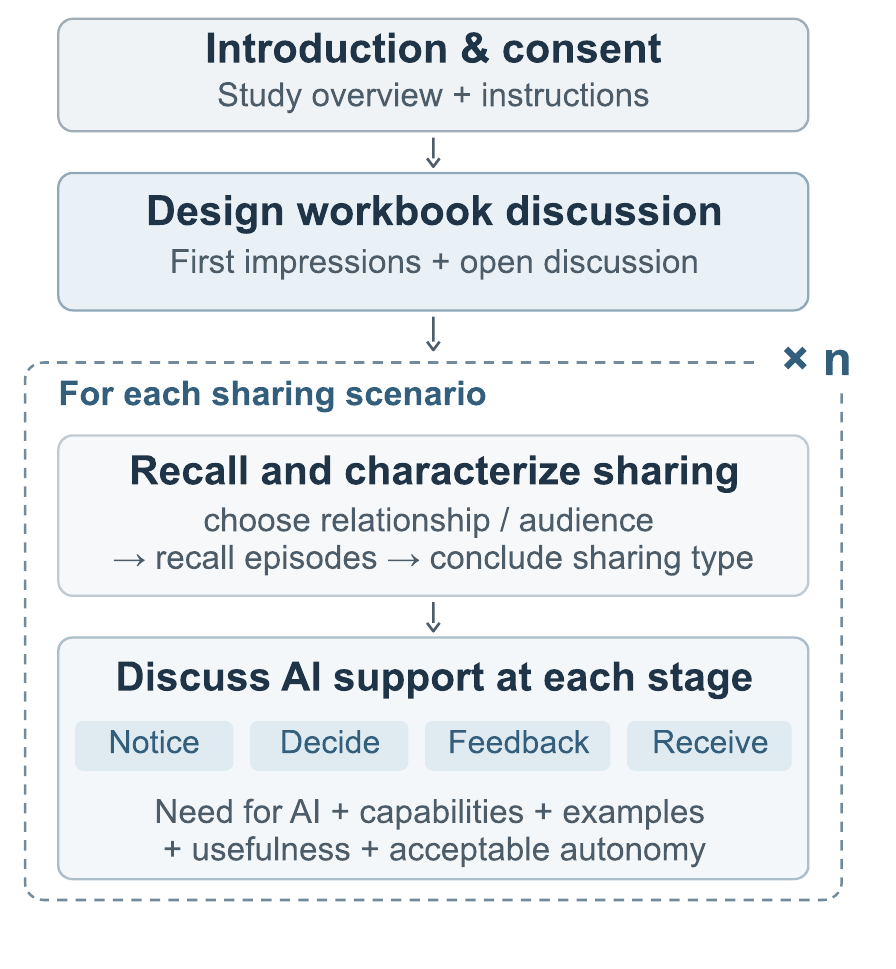}
        \caption{Overall pipeline. }
        \label{fig:study1-pipeline-overall}
    \end{subfigure}
    \hfill
    \begin{subfigure}[b]{0.7\textwidth}
        \centering
        \includegraphics[width=\linewidth]{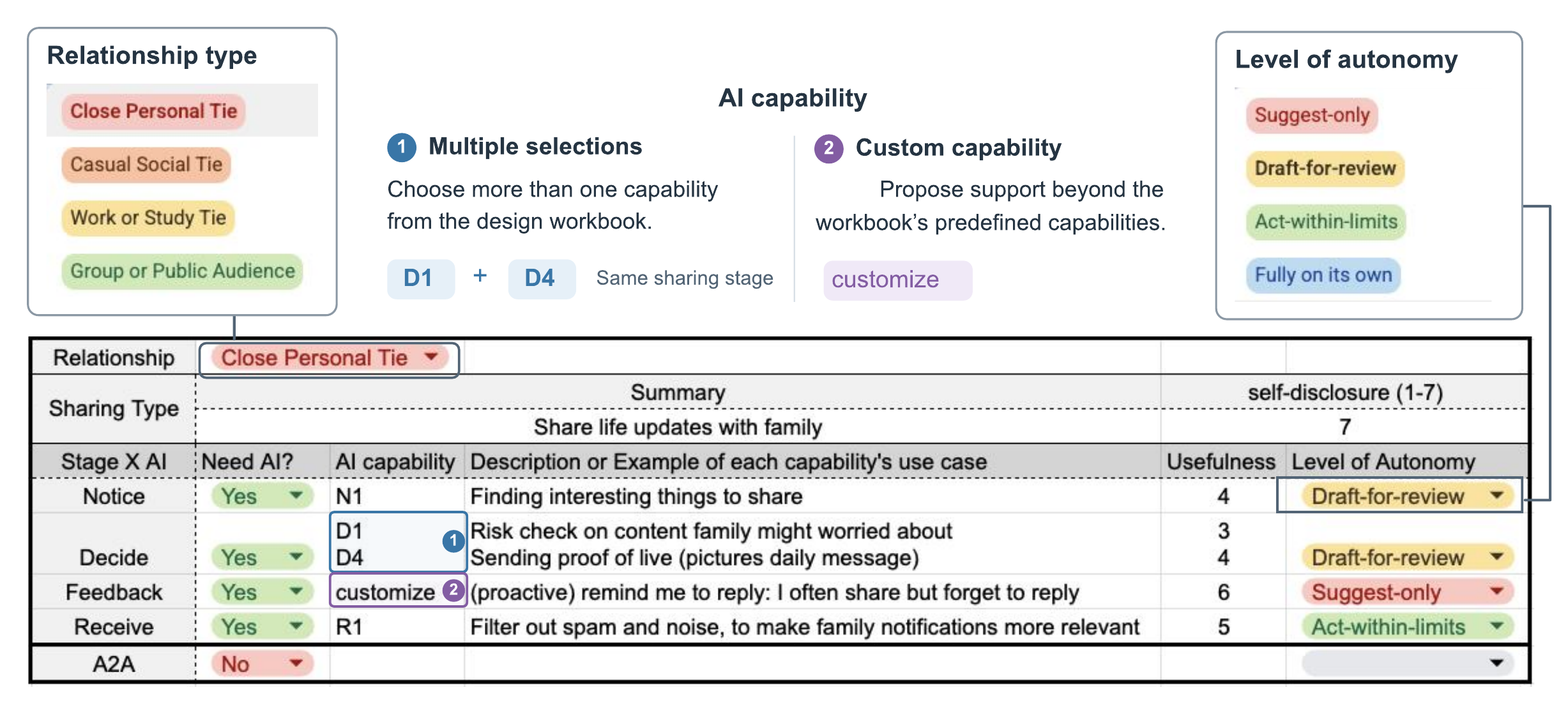}
        \caption{Form example.}
        \label{fig:study1-pipeline-form}
    \end{subfigure}
    \caption{User Study~1 illustration. }
    \label{fig:study1-pipeline}
\end{figure}

Figure~\ref{fig:study1-pipeline-overall} shows the overall study pipeline. At the beginning of each interview, we introduced the experiment outline and obtained participants’ written informed consent. Then we introduced the concept of sharing agent and explained the four-stage sharing framework. The whole interview was recorded for further analysis. The first half formal session involves participants to review the design workbook page by page. After viewing each proposed function and its examples, participants shared their first impressions and discussed its potential value, willingness to use, concerns, etc. This part normally will last approximately 40 minutes.

During the second half, participants reflected on their everyday sharing practices to fill-in several need tables, as shown in Figure~\ref{fig:study1-pipeline-form}. Guided by four relationship categories, they recalled specific experiences and summarized it as recurring sharing types. For each sharing type, participants completed the response form. The upper section recorded the relationship category, a brief description of the sharing type, and its perceived level of self-disclosure on a seven-point Likert-scale. Using the lower section of the form, participants considered whether and how AI could support that sharing type at each of the four sharing stages. They could select one or multiple capabilities from the workbook or propose custom capabilities. For each chosen capability, participants described its intended use, rated its usefulness on a seven-point Likert-scale, and selected their preferred level of AI autonomy. An A2A row was added to the form only when participants were willing to allow autonomous agent actions for the sharing type under discussion. This sequence of recalling a sharing type and discussing AI involvement was repeated for multiple sharing types across relationship categories.

\subsection{Findings that Informed Study 2}

\begin{figure}
    \centering
    \includegraphics[width=0.9\linewidth]{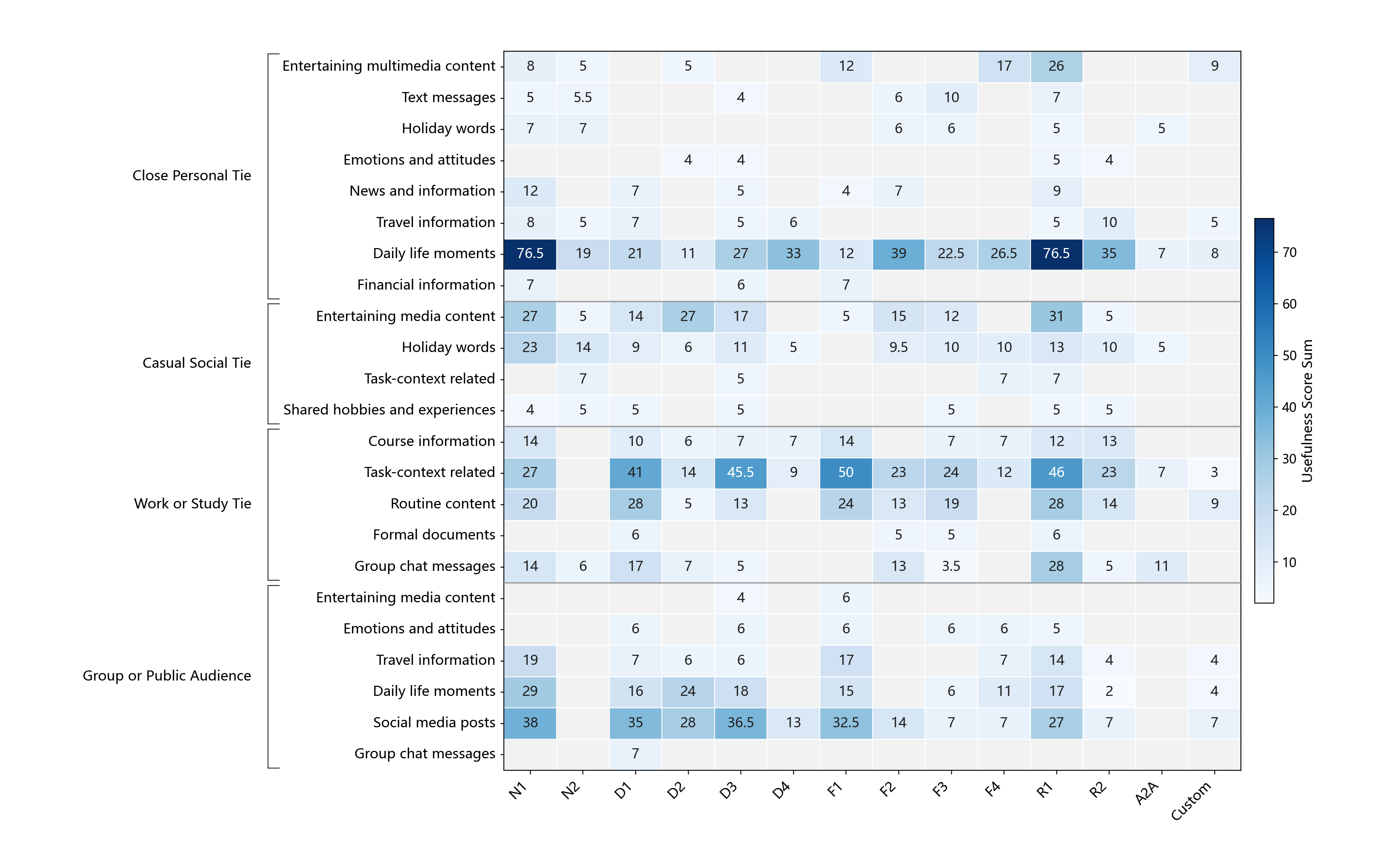}
    \caption{User Study~1 Heatmap.}
    \label{fig:study1-findings-heatmap}
\end{figure}

In this section, we analyzed the tables collected in the study to understand the needs for sharing agent across scenarios, which informed our prototype implementation and User Study~2. The recorded interview were later jointly analyzed with Study~2 interview, and results are reported in Section~\ref{sec:findings}.

We first organized the completed response forms by relationship category. Within each category, we grouped sharing types with similar content across participants into common sharing scenarios. For each scenario, we compiled the recorded usefulness ratings by capability, retaining separate categories for the 12 workbook capabilities, A2A sharing, and participant-proposed custom capabilities. We then summarized these ratings in a scenario-by-capability matrix, with each cell representing the summed usefulness score for that combination. The resulting matrix is presented in Figure~\ref{fig:study1-findings-heatmap}.

The highest scenario-level totals concerned daily-life sharing within close personal ties, task-related sharing within work or study ties, and social media posting to group or public audiences. These patterns guided our selection of contexts for Study~2. To support these contexts, we developed two prototypes: a laptop-based agent for work- and study-related sharing, and a phone-based agent for everyday sharing with close ties and group or public audiences. For this exploratory implementation, we omitted the autonomous capabilities N2 and D4, as well as A2A sharing, which received comparatively lower aggregate scores. Among the remaining capabilities, we considered usefulness scores alongside the capabilities and constraints of each platform to determine which functions to implement.

\section{Prototype Implementation}
\label{sec:prototypes}

\subsection{Prototype~1 \textit{``On Slack''}: Lab Sharing within Slack Channel}

Building on the work- and study-related sharing needs identified in Study 1, we developed a desktop prototype to support sharing among laboratory members. The prototype integrates a Chrome extension with a Slack application, allowing users to share content encountered during web browsing and engage in discussions in a shared Slack channel. It provides assistance for both sharers and recipients across the four sharing stages: Notice, Decision, Feedback, and Receiving.

\subsubsection{Functions and Interaction}

\begin{table*}[t]
    \centering
    \renewcommand{\arraystretch}{1.25}
    \setlength{\tabcolsep}{6pt}

    \resizebox{\linewidth}{!}{%
        \begin{tabular}{|
            >{\raggedright\arraybackslash}p{3.8cm}|
            >{\raggedright\arraybackslash}p{4.8cm}|
            >{\raggedright\arraybackslash}p{5.4cm}|
            >{\raggedright\arraybackslash}p{6.2cm}|}
            \hline
            \textbf{Function (workbook ID)} &
            \textbf{Trigger and context} &
            \textbf{Agent support} &
            \textbf{Interface and user actions} \\
            \hline
            \multicolumn{4}{|l|}{\textbf{Prototype 1 (desktop)}: work- and study-related sharing in the lab's Slack channel} \\ \hline
            Flag content worth sharing (N1) &
            Automatically while browsing supported less privacy-sensitive platform (papers, codebase related). &
            Identifies content matching the user’s interest profile and suggests sharing it, with an explanation of its relevance. &
            A ``Worth sharing?'' card appears on the page; the member dismisses it or continues into the composer. \\ \hline
            Draft the share (D3) &
            Through a sharing suggestion or by manually clicking “Draft a share” while browsing any webpage. &
            Generates text to accompany the shared content and revises it according to the user’s instructions. &
            The same browser sharing card used by N1; edit, adjust detail level, request further revisions, and click ``Send to Slack'' to share. \\ \hline
            Notifications for new shares (R1) & Automatically checks new content shared by others in the Slack channel. & Identifies shares relevant to the user’s interest profile and notifies the user. & A Chrome notification; click to open the original message in Slack. \\ \hline
            Follow-up notifications (F1) &
            Replies arrive on the member's shared posts in the channel. &
            Identifies unresolved questions or other follow-up interactions that warrant the user’s attention and notifies the user. &
            A Chrome notification; click to open the relevant thread in Slack.\\ \hline
            Draft replies (F3, R2) &
            On demand, through the ``Draft reply'' shortcut on a response to the user’s share. &
            Generates a reply based on the thread context and supports subsequent revisions. &
            A Slack modal; edit, adjust length or tone, further revision instructions, and click ``Send reply'' to post in the thread. \\ \hline
            Daily Digest (R1 extension) &
            On demand, when the user requests a summary of the day’s shares in bot entrance. &
            Selects and ranks shares based on interest profile, providing summaries, and links to the original messages. &
            A direct message from the agent in Slack; read the summaries and follow links to the original shares. \\ \hline
            \multicolumn{4}{|l|}{\textbf{Prototype 2 (phone)}: everyday sharing with close ties and group or public audiences, across messaging apps} \\ \hline
            Flag content worth sharing, with person and app (N1, D2) &
            Automatically while the participant browses any app the agent is allowed to read. &
            Filter user's interest based on attention, model call judges whether the content matching interest to potential target. &
            A floating card pop-up, showing the context the agent relied on; accept into the drafting panel, dismiss, snooze one hour, or lower the dial. \\ \hline
            Draft in the participant's tone (D3, F3, R2) &
            On demand, through the floating agent button, entered with different button. &
            Composes four drafts based on the current conversation, if D3, scan screen to comprehend media, agent-built profile of the contact, and user's writing style. &
            A panel opens over the app; the participant edits, regenerates, or accepts a draft. \\ \hline
            Risk-check before sending (D1) &
            Automatically While composing a long message. &
            Flags wording that could land badly and offers alternative phrasings; the check only advises. &
            A warning button appear on the keyboard, click then do risk check in a floating card and suggest alternatives. \\ \hline
            Watch the reply and follow up (F1, F2, F3) &
            Automatically reminds when reply from the other person arrives. &
            Watches for the reply; when it arrives, shows it, offers an analysis function of the conversation, and can draft the follow-up. &
            The reply, analysis, and drafted follow-up surface through the agent, F2 and F3 are optional. \\ \hline
            Triage incoming shares and draft replies (R1, R2) &
            Sharing-related notifications arrive from the participant's messaging apps. &
            Groups them into per-app triage modes ranging from immediate delivery to daily digests; when the participant chooses to answer, drafts the reply for confirmation. &
            Notifications arrive triaged or batched; the participant picks one, reviews the drafted reply, and sends it. \\ \hline
        \end{tabular}%
    }

    \caption{Functions and interactions supported by the two \textit{Sharing Agent} prototypes, with each function mapped to the design-workbook concepts of Study~1 (IDs referring to Table~\ref{tab:study1-workbook-functions}).}
    \label{tab:prototype-functions}
\end{table*}

\begin{figure}
     \centering
     \includegraphics[width=\linewidth]{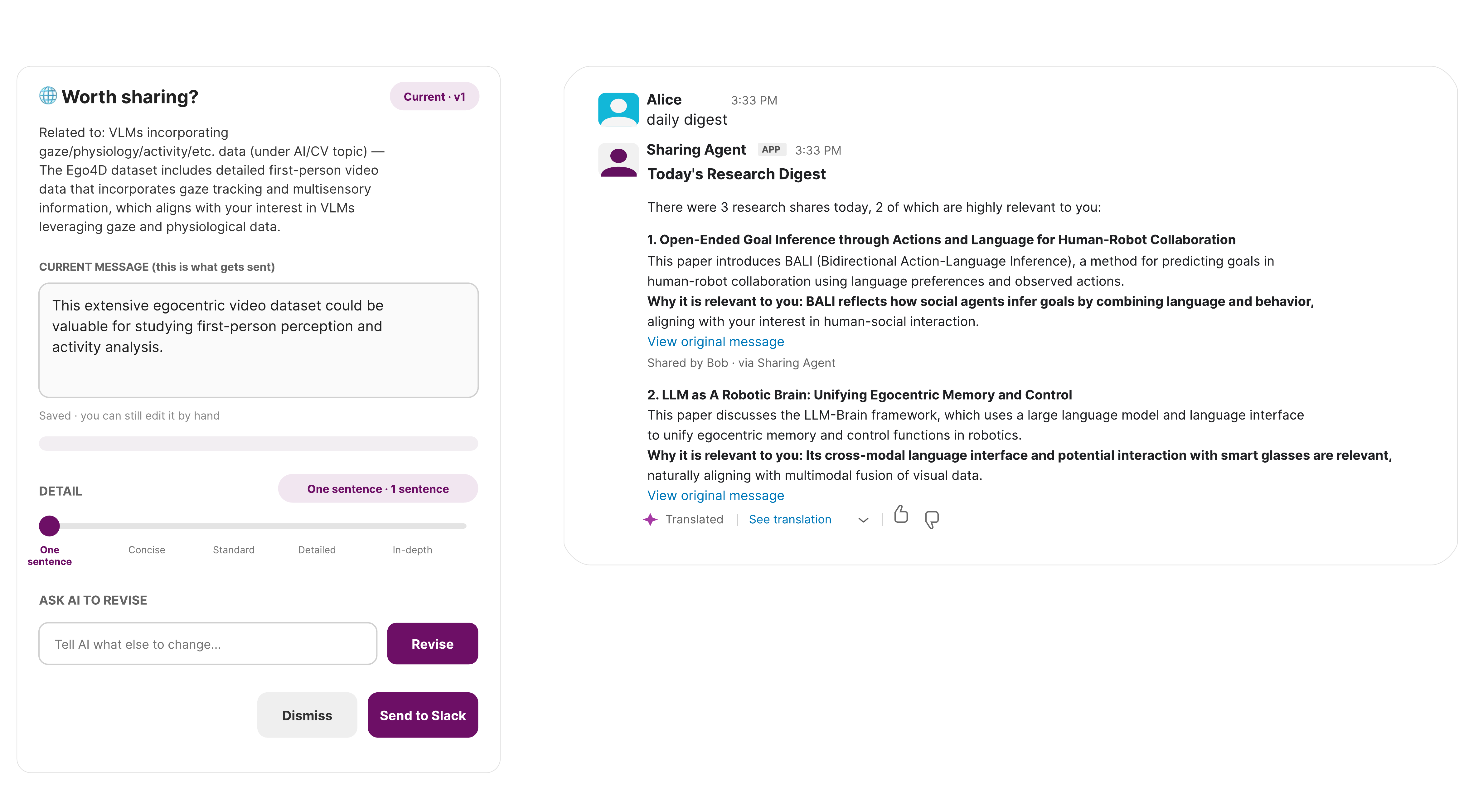}
     \caption{Desktop prototype functions as participants saw them. The figure presents selected UI views of the desktop prototype, showing the N1 proactive popup in Chrome (left) and the daily digest conversation in Slack (right) as examples.}
     \label{fig:slackon-functions}
 \end{figure}

Upper half of the Table~\ref{tab:prototype-functions} lixsted the functions and it's interaction of the desktop prototype agent. Apart from we implemented functions, Slack itself provides several AI abilities~\footnote{\url{https://slack.com/help/articles/25076892548883-Guide-to-AI-features-in-Slack}}. Figure~\ref{fig:slackon-functions} aggregates screenshots of these functions as participants saw them.

\subsubsection{Implementation}

Our laptop prototype comprises three components: a Chrome extension and it's local helper application, Slack App, and a backend server. The extension watches supported low-privacy-sensitive pages and hosts the suggestion card. The local helper runs as always-on local backend that holds the user's Slack credentials and fetch for incoming messages every minute through Slack API~\footnote{\url{https://api.slack.com/apps}}. Each incoming message will be filtered by LLM surface R1 and F1 notification to users through chrome notification. The server backs the functions accessed through Slack-side interface, including the reply-drafting, daily digest, and the profile editing. Local backend's profile synced automatically with profile edited through Slack and maintained in server. Local backend also maintain a database of user's engaged sharing episode to distinguish incoming messages for R1 and F1. All model call uses GPT-4o service hosted by Azure OpenAI~\footnote{\url{http://ai.azure.com/resource/deployments}}.

Implemented telemetries for the study involves separated two parts: chrome side interaction stays in local backend telemetries and on slack interaction with sharing agent were saved in backend server's telemetries. Both telemetries will be exported for further episode-based interview during offboarding and analysis (Section~\ref{sec:study2-pipeline}).

\subsection{Prototype~2 \textit{``Slack Off''}: Daily Sharing with Personal Mobile Phone}  

Everyday sharing with close ties drew the highest expected usefulness in Study 1, together with posting to group and public audiences, and this sharing happens across apps rather than inside any single one. We therefore built the second prototype, \textit{Slack Off}, as an Android application that follows sharing across the phone. The agent never sends on its own, and participants can inspect and control what it knows.


\subsubsection{Functions and Interaction}

\begin{figure}
     \centering
     \includegraphics[width=\linewidth]{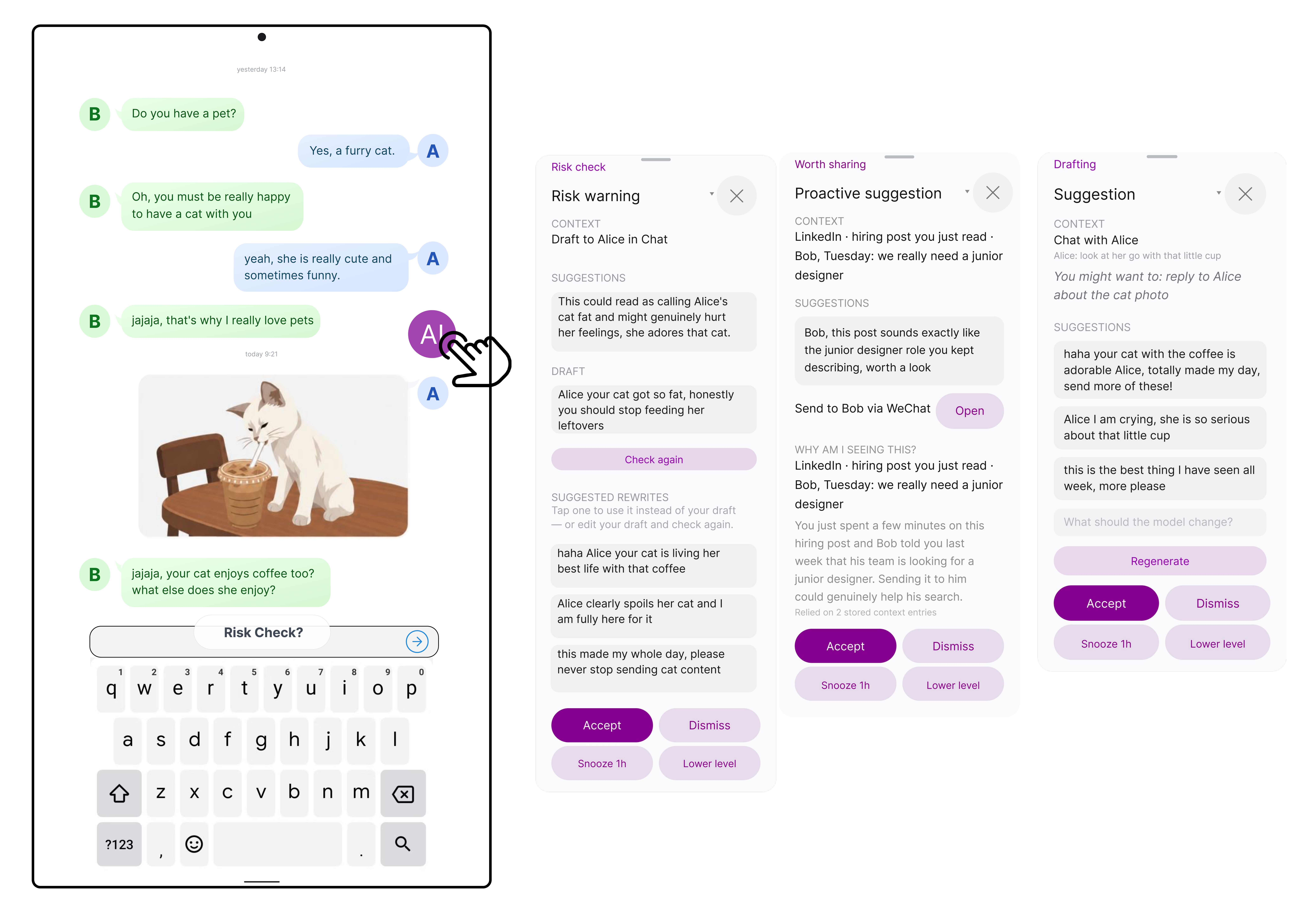}
     \caption{Phone prototype functions as participants saw them. From left to right, the figure shows the AI icon in the chat interface and the risk check, the proactive feedback reminder and the draft suggestion interfaces as examples of the phone prototype UI views. }
     \label{fig:slackoff-functions}
 \end{figure}

Lower half of the Table~\ref{tab:prototype-functions} listed the functions and it's interaction of the android prototype agent. Figure~\ref{fig:slackoff-functions} aggregates screenshots of these functions as participants saw them.

\subsubsection{Implementation}


Our Android prototype runs as an accessibility service and reads the visible text of current screen through Android's accessibility APIs~\footnote{\url{https://developer.android.com/reference/android/accessibilityservice/AccessibilityService}}. Screen reads only occurs inside an allow app list. Preprocessing runs locally inside the phone without any model calling due to data's sensitivity. It involves cleaning duplicated captures, grouping them into activity sessions, saving in local backend as digests. We specifically optimized screen reading for WeChat~\footnote{The most widely used local messaging platform in our study context, making support for it important for the prototype.} because it restricts accessibility reading.

A sharing profile anchoring agent's N1 + D2 suggestion is jointly maintained by users themselves and agents: users declare the people they share with and the topics they share with each, while agent also learn this profile through user's messaging behavior. When drafting or analyzing, the prompt assembles the current app, the chat history, the screen text, the profile of current messaging target, and user's writing style. Users also write a short personal profile in the app's settings which is included in every model call. Drafting can work with both text-based screen content or image-based screenshot analysis. All model calling uses ChatGPT~5.6 service hosted by Azure OpenAI.

Telemetries for the study are only implemented and stored locally. Telemetries will be exported for further episode-based interview during offboarding and analysis (Section~\ref{sec:study2-pipeline}).

\section{Study 2: In-the-Wild Deployments of the Sharing Agent}
We deployed the two prototypes in-the-wild. The desktop deployment ran for six days with members of a laboratory ($n = 11$). The everyday deployment ran for four days with five dyads ($n=10$) recruited from the general public.

\subsection{Study Protocol}

\subsubsection{Participants}

The desktop-agent deployment involved 11 members of a laboratory at local university; Table~\ref{tab:participant-demographics-slack-2} summarizes their demographic information. We assigned each participant one of four roles, \textit{sharer}, \textit{super sharer}, \textit{balanced}, or \textit{receiver}, based on recent sharing and workload, to keep sharing and receiving in the channel balanced. These roles were used solely to facilitate the execution of basic tasks and did not influence subsequent research-related behaviors.

The everyday deployment involved five dyads recruited from the general public. Within each dyad, the two participants had an existing relationship and already regularly sharing content with each other. Table~\ref{tab:participant-demographics-phone-2} summarizes their demographic information. In both study, we compensated each participant equivalently 500 RMB for their participation in the study. 

\begin{table}[!htbp]
\centering
\small
\renewcommand{\arraystretch}{1.08}

\begin{tabularx}{\textwidth}{@{}l l l l l l l@{}}
\toprule
Subject
& Gender
& Age
& Nationality
& Education
& \makecell[l]{Time in Lab}
& \makecell[l]{User Profile}\\
\midrule

S2-1
& Male & 26 & China & Doctoral
& 3-4 years & \makecell[l]{Generative UI; Just-in-time interventions;\\Wearable health; Behavioral sensing;\\Human-agent collaboration.} \\

S2-2
& Male & 23 & America & Master's
& less than 6 months & \makecell[l]{Egocentric gaze estimation; 
Smartglasses HCI;\\Cross-device multimodal fusion;\\Conversation-triggered reminds.}\\

S2-3
& Female & 26 & Russia & Master's
& 6-12 months & \makecell[l]{HCI; EEG; Adaptive intervention.} \\

S2-4
& Male & 24 & France & Master's
& 6-12 months & \makecell[l]{Camera based fatigue estimation method;\\Multimodal fusion; Fatigue induction tests;\\Mental workload; Mental fatigue.} \\

S2-5
& Female & 23 & China & Master's
& 1-2 years & \makecell[l]{Human-AI Collaboration; 
Proactive Agent Memory;\\
World Models \& Embodied AI;\\
Vision-Language Models.}\\

S2-6
& Male & 23 & China & Master's
& 1-2 years & \makecell[l]{Ubiquitous computing; Bio-sensing\\
rPPG; mental fatigue: AI for health.}\\

S2-7
& Female & 27 & Thailand & Master's
& 6-12 months & \makecell[l]{AI for Science; AI in healthcare;\\Human AI Collaboration; NLP; HCI.} \\

S2-8
& Male & 28 & Mexico & Doctoral
& 1-2 years & \makecell[l]{AI; 
Agents; 
AI for science; 
AI coding.} \\

S2-9
& Male & 23 & China & Master's
& 1-2 years &  \makecell[l]{VLM; 
Streaming video; 
Generative UI; 
Agentic RL.}\\

S2-10
& Female & 22 & China & Master's
& 6-12 months & AIGC
; VLM.\\

S2-11
& Male & 26 & France & Doctoral
& 1–2 years & Proactive AI on smart devices.\\
\bottomrule
\end{tabularx}

\caption{Summary of participant demographics in Study~2 desktop study.}
\label{tab:participant-demographics-slack-2}
\end{table}


\begin{table}[!htbp]
\centering
\small
\renewcommand{\arraystretch}{1.08}

\begin{tabularx}{\textwidth}{@{}l l l l l l l@{}}
\toprule
Dyad-Subject
& Gender
& Age
& Education
& Student Status
& Partner Relationship
& \makecell[l]{Number of shares in the past four weeks}\\
\midrule

D1-S1
& Female & 24 & Master's
& Student & Friends & 11 or more \\

D1-S2
& Male & 24 & Bachelor's
& Non-student & Friends & 3-5\\

D2-S3
& Female & 26 & Master's
& Non-student & Romantic partners & 11 or more \\

D2-S4
& Male & 28 & Doctoral
& Student & Romantic partners & 6-10 \\

D3-S5
& Female & 27 & Bachelor's
& Non-student & Romantic partners & 11 or more\\

D3-S6
& Male & 25 & Bachelor's
& Non-student & Romantic partners &11 or more\\

D4-S7
& Male & 23 & Doctoral
& Student & Romantic partners & 3-5\\

D4-S8
& Female & 25 & Doctoral
& Student & Romantic partners &11 or more \\

D5-S9
& Female & 21 & Bachelor's
& Student & Friends & 11 or more \\

D5-S10
& Female & 21 & Bachelor's
& Student & Friends & 11 or more \\

\bottomrule
\end{tabularx}

\caption{Summary of participant demographics in Study~2 mobile study.}
\label{tab:participant-demographics-phone-2}
\end{table}


\subsubsection{User Study Pipeline} \label{sec:study2-pipeline}

\begin{figure}[H]
    \centering
    \begin{subfigure}[b]{0.42\textwidth}
        \centering
        \includegraphics[width=\linewidth]{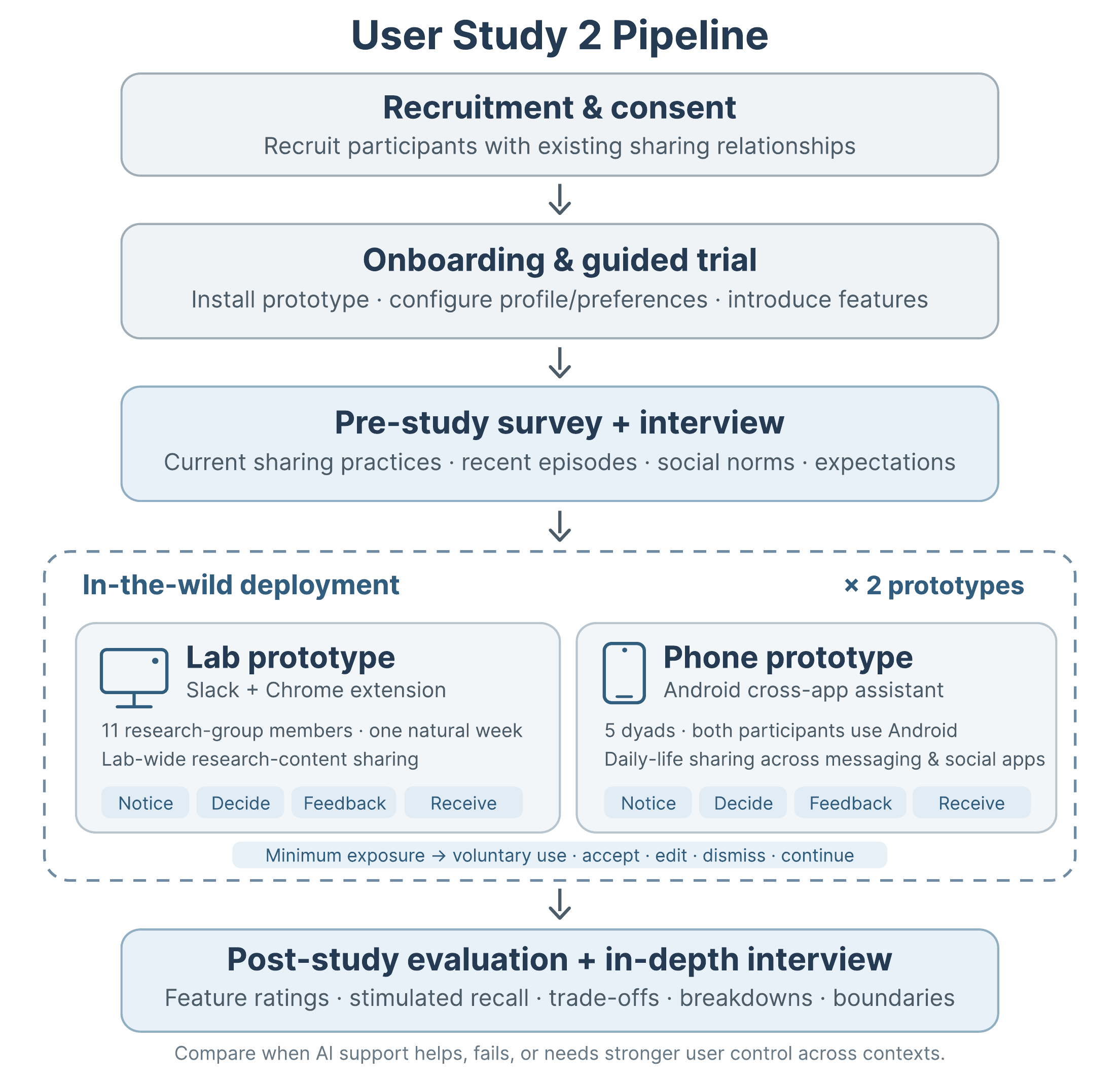}
        \caption{Overall pipeline. }
        \label{fig:study2-pipeline-overall}
    \end{subfigure}
    \hfill
    \begin{subfigure}[b]{0.53\textwidth}
        \centering
        \includegraphics[width=\linewidth]{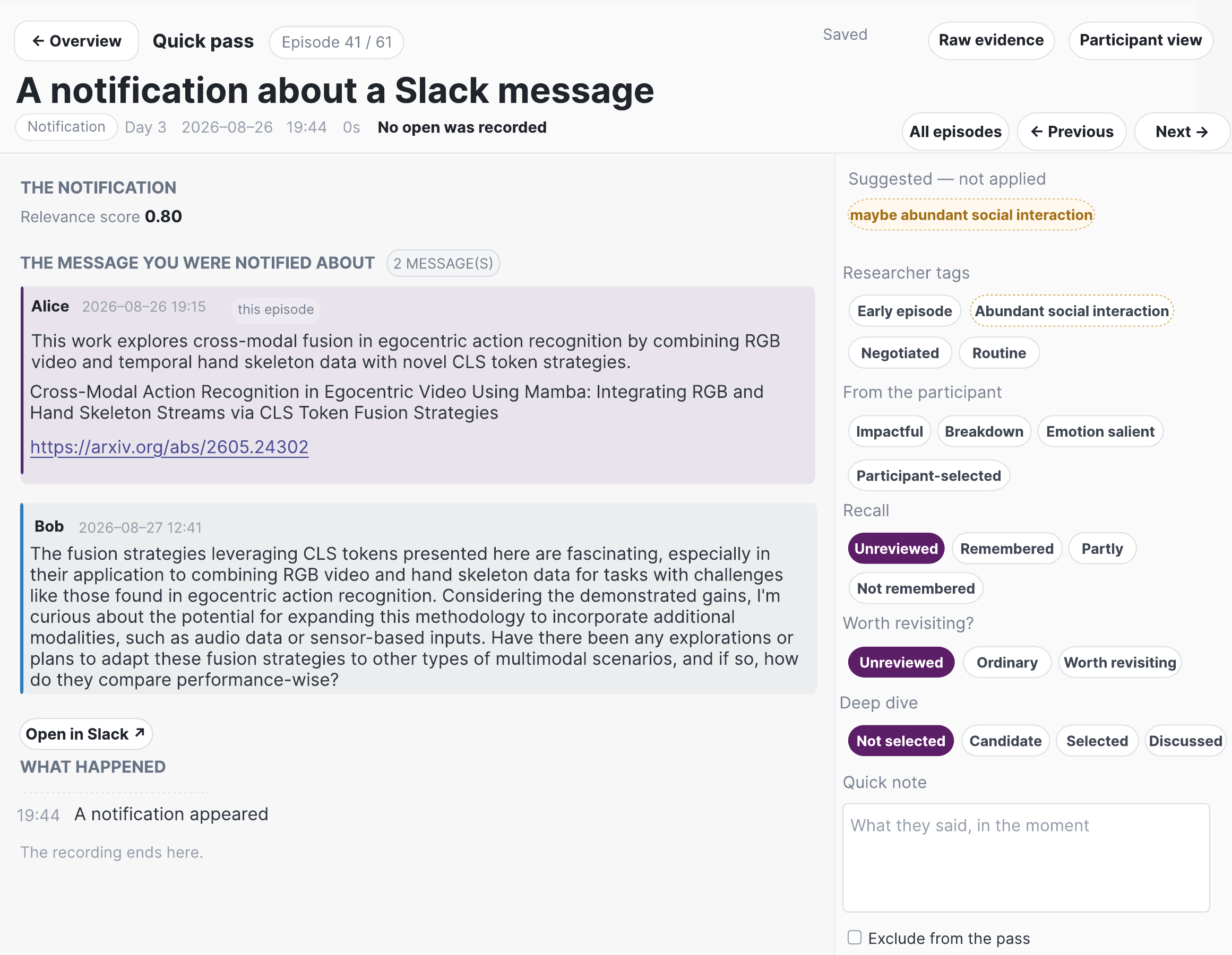}
        \caption{Review webpage example.}
        \label{fig:study2-pipeline-shot}
    \end{subfigure}
    \caption{User Study~2 illustration. }
    \label{fig:study2-pipeline}
\end{figure}

Figure~\ref{fig:study2-pipeline-overall} shows the pipeline for User Study~2. Each deployment began with an onboarding session in which researchers helped participants install the system, introduced its functions, and explained the study requirements. Participants then completed a questionnaire about their sharing practices and a semi-structured pre-interview, in which they recalled recent sharing episodes and the reasons behind those outcomes, and described their expectations for the system.

During the deployments, participants used the prototypes daily in their natural sharing activities while meeting minimum usage requirements. Desktop participants used at least one agent function, interacted in the channel, and spent at least 15 minutes in Slack each day, with reverse tasks requiring sharers to react to others’ shares and receivers to initiate their own. Phone participants completed at least three drafting uses, three risk checks, one share to their partner while apart, and 15 minutes in their everyday messaging apps each day. Each remaining function was used at least twice across the study, including three uses to interact with someone other than their partner.

At the end of each deployment, participants completed an offboarding session that combined brief ratings with an episode-grounded interview. During the evaluation, participants rated each function along six dimensions and were asked to think aloud to capture their perceptions. These verbal accounts were subsequently analyzed to identify participants’ opinions. The core of the offboarding was a stimulated-recall walkthrough of participants’ recorded sharing activity. This process was done with the facilitation of a self-developed webpage application that visualize telemetries (Figure~\ref{fig:study2-pipeline-shot}). For each prototype, the interviewer reviewed recorded sharing episodes with participants, who confirmed their recollections and identified which agent actions they had accepted, modified, or rejected. Participants also tagged episodes and selected those for in-depth discussion. Phone participants also uploaded screenshots of messages from selected episodes.

The interview go through two main topics. First, for each selected episode, we reconstructed the sequence from the situation and intention to the agent’s involvement, participant’s judgment, and social outcome, and asked how it might have unfolded without the agent. We then discussed the overall experience, focusing on the participant–agent division of labor, changes in sharing and social interactions, and boundaries for future use. For phone participants, the session concluded by a additional joint interview to align their intentions, the course of events, and AI use for the same episodes. They also used the previously uploaded screenshots to judge whether the messages had been sent by the agent.

\subsection{Joint Interview Coding and Analysis Methods}
We analyzed the interview data in two coding cycles, with four authors involved in the analysis~\cite{saldana_coding_2025}. We first calibrated our coding approach through independent coding followed by group discussion. For each study, all four authors coded the same two transcripts independently and compared their codes through group discussion, focusing on aligning coding granularity and interpretations. For Study~2, these two transcripts were selected from both onboarding and offboarding to provide coverage of the experimental workflow. The remaining transcripts were then distributed evenly to each author for individual coding.

The first coding cycle focused on descriptively capturing participants' perspectives and experiences as expressed in the interviews. During the initial calibration discussions, we developed descriptive prefixes to indicate the focus of each code, including \textit{envision}, \textit{boundary}, \textit{expectation}, \textit{concern}, \textit{positive}, \textit{negative}, \textit{controversial}, \textit{impact}, and \textit{view}. The first four prefixes primarily captured participants' perspectives before using the system, including how they envisioned AI-mediated sharing, where they drew boundaries around its use, what they expected from it, and what they were concerned about. The remaining prefixes accounts for participants' experiences with the system. \textit{positive}, \textit{negative}, and \textit{controversial} captured participants' experiences, reactions, and evaluations of the system, while \textit{impact} captured participants' perceptions of how the system affected their sharing practices or social interactions. We used \textit{view} for other opinions or observations that did not fit these categories. These descriptive prefixes were not treated as mutually exclusive categories.

In the second coding cycle, we organized and interpreted these codes in relation to the three research questions. We compared codes within each RQ, examined similarities and differences across participants and study stages, and grouped related codes into broader themes. We revisited the underlying quotes during this process to ensure that the themes remained grounded in the interview data. These themes form the basis of the Findings, which are organized around RQ1, RQ2, and RQ3.

\section{Findings} \label{sec:findings}

In this section, we present the themes discovered through analysis with \textbf{bold font}. Findings from Study 1 and the onboarding interviews in Study 2 are presented under RQ1, while findings from the offboarding interviews in Study 2 are presented under RQ2 and RQ3.

\subsection{RQ1: How do people envision AI supporting the sharing process?}

\subsubsection{Expectations of Agent Participation in Sharing}

Participants expressed a wide range of expectations for how an agent could be engaged in the sharing process. 

\textbf{Understanding people and what shapes their sharing.} 
Participants' expectations for the agent's understanding echoed established expectations for personal agents, including being context-aware, situation-aware, personalized, and sensitive to users' intentions and preferences~\cite{schiaffino2004user,schiaffino2006polite, wang2024g, chen2025collabentry, wang2026egointrospect, li2025satori}. 
We do not elaborate on these widely recognized capabilities here.

\textbf{Assisting the practical work involved in sharing.}
Building on expectations for the agent's understanding, participants wanted it to take an active role in the sharing process. Such assistance could occur at different points throughout the sharing process and arose in two broad ways. First, they wanted the agent to act when they lacked the time or motivation to handle sharing-related tasks, especially when they were busy and faced a large volume of incoming shares. Second, they hoped the agent could support sharing tasks that they found difficult to handle well. As senders, they wanted the agent to check appropriateness and lower the psychological barrier to initiating it. As recipients, they wanted the agent to help them keep up with important information and navigate unfamiliar topics. Overall, they saw the agent as making the process smoother and more engaging while creating value for the people involved.

\textbf{Becoming a partner in shaping sharing practices.} 
As the agent comes to understand and engage in users' sharing over time, participants saw it becoming a partner in their sharing process, going beyond assisting to participating in and gradually reshaping the practice itself. In the shorter term, they imagined the agent taking on broader roles in sharing. It could automatically surface related information or connect people with similar interests based on their everyday preferences, potentially generating new ideas or opportunities for collaboration. They also hoped the agent could participate in sharing as an independent account, boosting interactions. For example, S2-1 envisioned proactive prompts to revive a long-silent group:
\begin{quote}
\textit{``Because I think, like, for example, with the group chat I was just talking about, if it’s been quiet for a while, and then something happens that kind of brings it back to life, I think that would be really nice. It could be a good opportunity to start sharing again. ''}
\end{quote}

Over the longer term, participants envisioned a more developed division of labor between themselves and the agent. They expected the agent to learn from their interactions and gradually infer their sharing habits. They imagined taking on a role similar to a “general manager”, with the agent acting as an executor that could determine appropriate ways to send and receive shares in pursuit of their broader social goals, as S1-3 mentioned: \quoteinline{Yeah, and I can adjust it as well. For example, if I want to say more in this group going forward, I can just tell it that, and it can increase the frequency a bit.}
D1-S2 further imagined an AI avatar that could take over parts of the sharing process on their behalf, representing a more extensive form of delegation within this evolving partnership. Beyond how sharing was carried out, participants also imagined this long-term partnership changing what sharing could bring to them. They expected the agent to broaden their access to information and perspectives, while deeper sharing supported by the agent could stimulate their interests in learning and research and contribute to their own development. As S2-11 noted:
\begin{quote}
\textit{``Yeah, I think it's valuable if it's managed to...like proposed me like a sort of...deep article from whatever like that is seems are unrelated but is actually useful like you think. Can really understand this and really helps. That would be crazy.''}
\end{quote}
Thus, participants saw continued participation as enabling the agent to develop its own understanding of how to work with them, ultimately expanding what sharing enables them to do.

\subsubsection{Concern About Potential Drawbacks}
This section describes the risks participants anticipated as an agent became more involved in sharing. These concerns referred to possible failures and consequences rather than harms that had necessarily occurred.

\textbf{Established concerns about privacy and agent reliability.} Participants raised concerns consistent with prior research on personal AI agents, such as potential privacy violations, limited system capabilities, inaccurate inferences or actions, and difficulty recognizing users' underlying intentions~\cite{cowan_help_2017, lee2024deepfakes, oh2024better, li2025satori, wang2026egointrospect}. Because these issues have been extensively documented, we do not discuss them in detail. Instead, our analysis focuses on concerns more specific to AI-supported sharing communication concerns.

\textbf{Threatening interpersonal relationships.} 
Participants were concerned that sharing AI usage could negatively affect interpersonal relationships in two ways. The first way stemmed from the perceived formulaic and perfunctory of AI-style messages. When used for interpersonal sharing, such messages could make interactions feel less human and emotionally engaging. This could reduce people’s willingness to read, respond to, or participate in the interaction, resulting in less frequent and less reciprocal communication. For example S1-7 mentioned, \quoteinline{It creates quite a disconnect, and I think it could really discourage the other person from wanting to interact.} Over time,  such diminished engagement could weaken the sense of connection and intimacy within interpersonal relationships.

The second pathway arose from participants' concern that AI may not have sufficient ability to fully understand the sharer's contextual or habitual intentions. Consequently, AI-mediated sharing could obscure or distort the sharer's original viewpoints, and even might alter their established sharing habits, such as how or how frequently they share. These changes could potentially causing recipients to feel uncertain. AS S2-4 said \quoteinline{If everyone has an agent in the future, we may no longer know how much the person was actually involved. Even if they did contribute, the recipient would probably assume that it was all written by AI anyway.} Such uncertainty could lead to misunderstandings and distrust between people and affect their daily interaction, ultimately straining their interpersonal relationships. 

\textbf{Increasing social and psychological burdens.} We found that sharing agents could burden users through both insufficient understanding and excessive interpretation. When an agent fails to adequately understand a user’s social interests and current circumstances, it may generate  notifications at inappropriate time and with irrelevant content, creating communicative pressure and burden. In contrast, when an agent over-interprets conversational content and social dynamics, it may provide unnecessary analyses or advice, thereby increasing the user’s psychological burden.

Paradoxically, highly effective AI support could introduce another form of burden by fostering dependence. S1-3 anticipated that: 
\begin{quote}
    "In many situations, we might rely on the agent to send messages that we would otherwise write ourselves... and then we may have no recollection of the interaction at all. … When the other person responds with their thoughts... we might have already forgotten what we sent them in the first place."
\end{quote} Such dependence could itself become a source of anxiety, as users worried that they might overlook important occasions, forget to respond, or be perceived by others as inattentive.

\subsubsection{Boundaries of Acceptable AI Involvement} Alongside their expectations and concerns, participants articulated boundaries around when and how they would accept AI involvement in sharing.

\textbf{Retaining control over sharing decisions and agent actions.}
Participants expected to retain authority over sharing decisions and the actions taken by their agents. They expressed this boundary in two ways: by specifying what they wanted to do themselves and by setting limits on what their agents could do. The former included judging whether something was worth sharing, choosing its audience and platform, deciding when to receive notifications, and replying to others. The latter included requiring drafts to follow users' own ideas, restricting agents to notifications or suggestions, and requiring authorization or review before sending messages. Taken together, these positioned user control as a requirement spanning the sharing process, including both the judgments guiding assistance and the actions that followed. 

This emphasis on user control stemmed in part from limited trust in AI's ability to infer users' intentions to share or reply. S1-14 further proposed that users should assess the risks posed by the agent's own actions.

\textbf{Preserving the human participation that gives sharing meaning.}
Participants viewed personal expression and engagement with others as part of what made sharing meaningful. They associated sharing with emotions and memories, engagement with content they valued deeply, and intimate interaction with close others, making their own participation part of the value of these exchanges. This understanding shaped which parts of sharing they were unwilling to delegate to AI. Many participants therefore considered fully delegated A2A sharing unsuitable, emphasizing that people needed to remain involved on both sides of an exchange. As S1-6 mentioned, \quoteinline{Maybe it feels kind of interesting at first, but later on, I don’t think it’s really that necessary, because… I feel like expressing and sharing needs both people to be involved.} 

This understanding also supported delegation when participants saw less value in their own involvement. Low-stakes sharing actions, such as repetitive or mechanical replies, could therefore be delegated to AI.

\textbf{Contextual and personal variation in boundaries.} Whether participants wanted AI to help is also context-dependent. Some participants preferred to read and reply to messages themselves when they were not busy. AI-assisted replies were also described as less acceptable when recipients were dealing with urgent or serious matters.

Across interviews, we also identified opposing views that highlighted individual differences in the boundaries of AI involvement. These tensions concerned whether AI should write on users' behalf, whether sharing in close relationships required risk checks, and whether A2A sharing was acceptable within those relationships. For example, S2-7 stated \quoteinline{because you don't have any, uh, you don't feel stressed about it when using AI with your best friend}, whereas S1-7 stated \quoteinline{if it’s a really close relationship, having it directly share things for me might feel a bit like just completing a task... I might become a little more emotionally detached}, highlighting a tension around delegation within close relationships. What counted as acceptable AI support for one participant could therefore cross another's boundary, even within a similar relationship.

\subsection{RQ2: How do people use and experience AI support when sharing with others online?}

\begin{figure}[!htbp]
    \centering
    \begin{subfigure}[b]{0.49\textwidth}
        \centering
        \includegraphics[width=\linewidth]{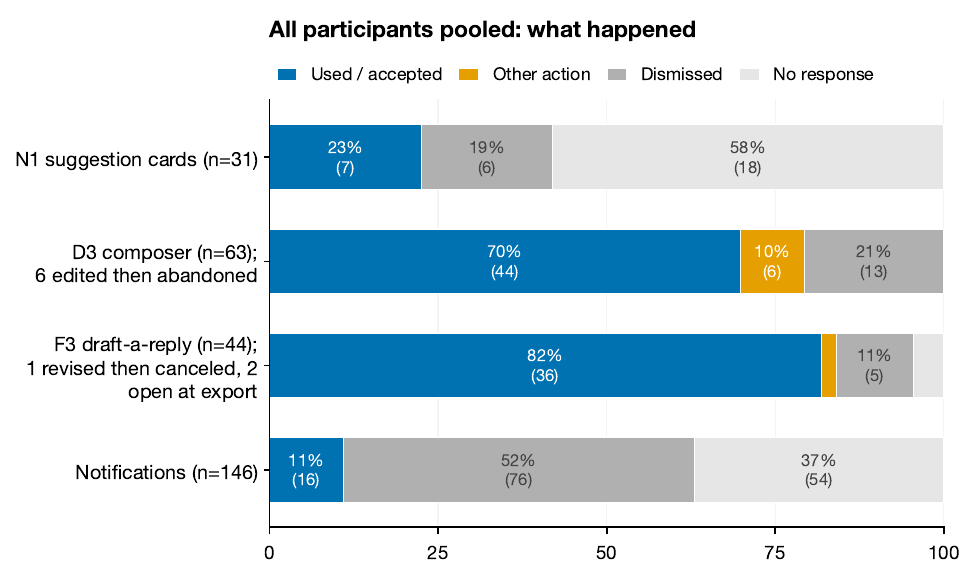}
        \caption{Desktop usage overview. }
        \label{fig:slack-usage-overview}
    \end{subfigure}
    \hfill
    \begin{subfigure}[b]{0.46\textwidth}
        \centering
        \includegraphics[width=\linewidth]{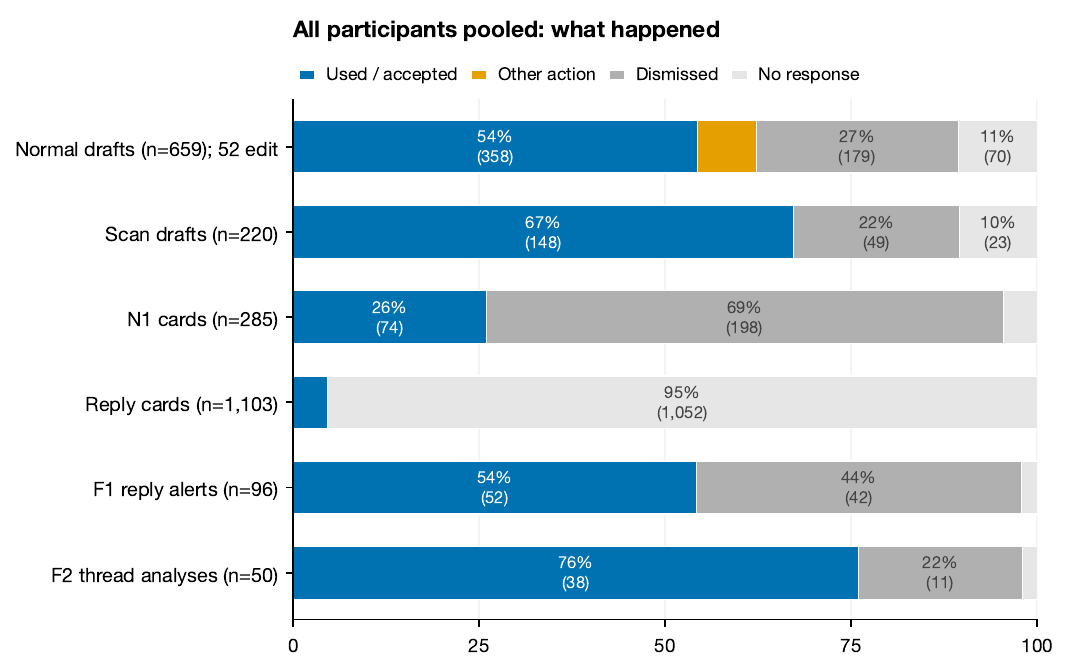}
        \caption{Phone usage overview.}
        \label{fig:phone-usage-overview}
    \end{subfigure}
    \caption{User Study~2 usage overview. }
    \label{fig:study2-overview}
\end{figure}

\begin{figure}[!htbp]
    \centering
    \includegraphics[width=0.7\linewidth]{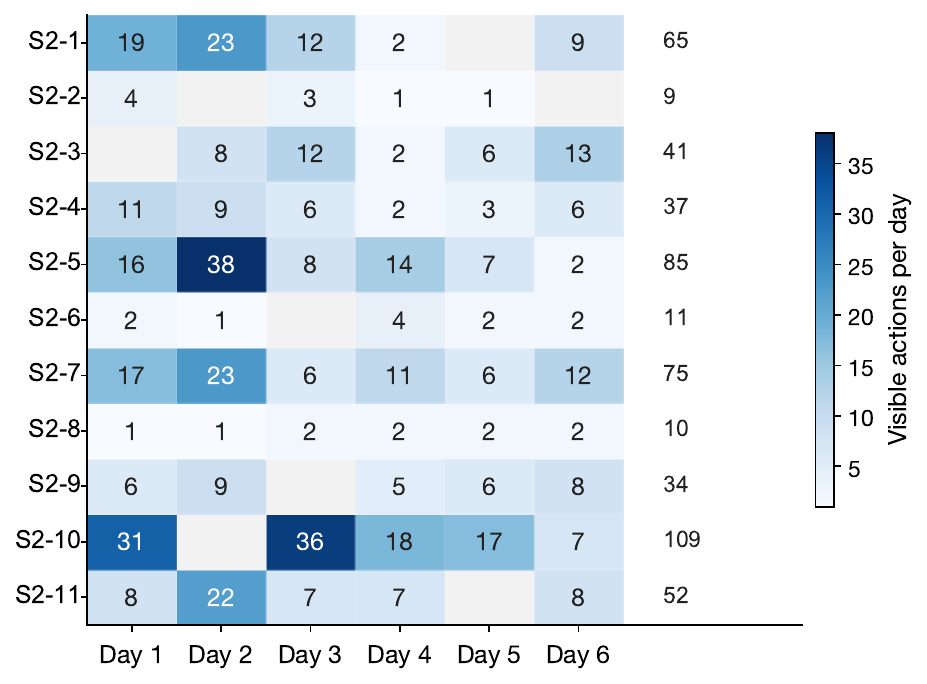}
    \caption{Lab user activity.}
    \label{fig:slack-study-activity}
\end{figure}

We recorded the overall usage of each prototype across the two deployments and tracked the daily usage amount of Slack participants used the agent. Across the two overviews in Figure~\ref{fig:slack-usage-overview} and Figure~\ref{fig:phone-usage-overview}, Despite the relatively short deployment period, participants used all features multiple times, exceeding the minimum usage required. In terms of feature distribution, draft was used more frequently and had a higher acceptance rate than the proactive features (N1 and notification-based features). Figure~\ref{fig:slack-study-activity} suggested that slack participants also showed noticeable variation in usage frequency. Despite these individual differences, usage generally declined over the course of the deployment. We further analyzed participants' reported experiences with the agent during the retrospective interviews, focusing on both positive and negative aspects of their use.

\subsubsection{Positive experiences with the sharing agent} \label{sec:findings-RQ2-positive}
We organize participants' positive experiences around two forms of support: (1) composing shares and replies, and (2) keeping up with relevant information and interactions. Some participants linked these experiences to greater confidence and willingness to share or respond; we discuss how these experiences relate to perceived changes in sharing practices and social interactions under RQ3.

\textbf{AI drafts reduced the effort of composing shares and replies and supported more effective expression.}
Participants primarily valued AI drafts for easing two main burdens in composing messages. First, AI’s basic writing capabilities helped participants put their thoughts into clear, concise messages. Drafts also addressed problems with wording or sentence structure. Second, participants often struggled to decide what to write or how to reply. AI-generated candidates offered ideas to help them get started. As D4-S7 stated, \quoteinline{So I thought, maybe it could help me think it through a bit, and maybe give me some inspiration. What it gave me, even though the final result didn’t look that great, still felt helpful.} Meanwhile, participants also valued the quality of the messages AI helped them produce. Some felt that drafts offered better wording than they could produce themselves or added depth to their messages, e.g., drafts helped them phrase questions without appearing uninformed. Some participants also appreciated AI wording as more neutral.

As recipients, participants raised several concerns about AI-generated drafts, which we discuss as \textit{negative} in the following subsubsection. Nevertheless, they felt that AI could reliably meet a basic requirement: keeping replies relevant to the shared content. As S2-1 stated, \quoteinline{Normally, when two people are talking...the other person might not have read it and might say something that has nothing to do with it. But at least the AI knows what it is about, so even if it’s AI-generated…} This relevance, together with the drafts’ formal style, made the replies seem particularly suitable for interactions with less familiar others.

\textbf{Staying informed through personalized support.\footnote{This finding is based exclusively on the Slack setup; all other findings in this section are drawn from both the Slack and phone setups.}} Participants appreciated the agent’s use of their interest profiles to filter incoming information. They described fewer irrelevant interruptions and less time spent catching up on message history. Reminders also helped them notice feedback promptly and brought forgotten replies back to their attention. A further case highlighted this appreciation of personalized support. S2-5 followed a notification to an arXiv paper already shared in the group. The agent then suggested sharing it back to the same group. Although redundant, this second prompt reinforced their sense that the paper matched their interests, making them want to read further. 
\begin{quote}
    \textit{``...click into someone else's post and it (N1) pops up... it's fine, not a big deal to close it. And actually, it kinda makes me check it and confirm it really has something to do with me.''}
\end{quote}

\subsubsection{Negative experience with sharing agent} \label{sec:findings-RQ2-negative}
Despite these positive outcomes, participants also encountered negative experiences with the sharing agent, which emerged in similar stages of the sharing process where AI support was provided. Some concerns participants raised before using the agent also materialized in practice, confirming challenges that they had anticipated.

\textbf{AI drafts lacked deeper insight and could hinder the natural progression of sharing.}
At a broad level, participants repeatedly described AI-generated language as stiff and sometimes unclear, with a homogeneous style. One participant noted that this style could be amplified when agents communicated with one another.

Beyond the language style, participants identified different limitations depending on the role of the draft. First, when used to compose the initial message accompanying a share, agent drafts could lack deeper insight into the material, making it harder for recipients to understand the sender’s rationale for sharing it. Second, when used to compose a reply, agent drafts could fail to capture the interpersonal considerations behind the exchange, or focus on the wrong aspects of the share, weakening its relevance to the ongoing conversation. 

These unsatisfactory agent drafts could affect how the sharing process progressed. As senders, participants might experience additional effort when revising or regenerating agent drafts, increasing the burden of composing and reducing their sense of control. In some cases, they might even choose to abandon sending the message altogether, preventing the sharing from taking place. Like D2-S4 mentioned something similar,\quoteinline{I think I might have tried it out at the time. And after I finished, I remember feeling like the tone was kind of weird. It gave me this very Doubao\footnote{Doubao, an AI assistant, has developed a distinctive and widely recognized conversational persona in Chinese social media, where its characteristic “AI-like” style is frequently referenced and playfully memeified.}-like feeling, so I didn't really dare to send it.}
As recipients, perfunctory or irrelevant replies could make the conversation harder to continue naturally, disrupting the flow of the exchange and leaving users confused, especially when the conversation was already developing into a serious and substantive exchange. Such interruptions could also evoke negative feelings. As D2-S3 noted, \quoteinline{Like, sometimes I'm just objectively stating some facts and talking about something, and then all of a sudden it starts sounding so AI-like, and I'm just like, what is this?}

\textbf{Inappropriate proactive reminders could become disruptive.}
For proactive reminders from the agent, participants identified two situations in which such support could become inappropriate and lead to negative experiences. First, the agent could choose the wrong timing, interrupting participants' workflow when they were busy or focused on other tasks. Second, it could recommend irrelevant or excessive content, disrupting participants' everyday routines and, in some cases, even interfering with their decision-making. These unsatisfactory proactive reminders, particularly when they occurred repeatedly, could increase the burden of processing messages and responding to them. Moreover, because these reminders were explicitly marked as being “relevant”, their frequent occurrence could further heighten participants' perceived pressure to respond, making it harder to ignore or defer them. S2-6 described it as: \quoteinline{I was basically tagged to reply to that message, so I had to respond.} 
This could reduce participants' sense of control over sharing and responding, and further undermine their trust in the agent.

\subsection{RQ3: How do people perceive or anticipate AI support affecting their sharing practices and social interactions?}

\subsubsection{AI-Support Catalyzing Sharing and Social Interaction}

Participants perceived AI support as encouraging both the initiation of sharing and participation in the exchanges that followed. Proactive sharing prompts increased their willingness to share, while targeted reminders highlighted relevant content and encouraged them to join discussions. Drafting support also helped them contribute replies and continue exchanges around shared content. Participants associated these forms of support with a gradual lowering of barrier for sharing. As noted by S2-7, \quoteinline{...stress for sending each message will be much more lower...then revision of each message will be less frequent...Hm I say I feel comfortable to use it, but should I reply to this guy or not i-still depend on my feeling... but it's (standard barrier) more easier.} Taken these advantages together, participants reported \textbf{sharing more frequently with AI support in short-term.}

\textbf{Participants linked this increased participation to a stronger sense of social connection.} They described how responses to their shares helped build connections, while continued exchanges brought them closer to others and helped them feel more integrated into the group. As D3-S5 described,

\begin{quote}
    \textit{Yeah it does have impact, definitely more interaction. Like, my partner used to send me messages that were pretty simple and concise, and there wasn’t much of a caring tone. He’s kind of that... stereotypically blunt... Even though it (AI-draft) might feel a bit stiff or AI-generated... I still feel like it’s more of the kind I need... this can change the tone, the way things are said... It can change the atmosphere of the whole chat... and I think I do feel closer to the other members (partner), more intimate.}
\end{quote}

Participants particularly highlighted the value of this support in interactions with weaker ties, where the agent was perceived as reducing the psychological barrier to initiating contact. They also saw benefits in formal or socially distant exchanges, valuing AI support for helping them initiate interactions they might otherwise hesitate to enter.

Building on these perceived changes, \textbf{participants envisioned longer-term benefits for their relationships and the development of a more active sharing atmosphere.} They anticipated that continued AI support for sharing and responding could improve the quality of their social interactions over time. At the group level, they envisioned the combination of a sharing agent and a group channel as helping create an atmosphere that encouraged members to initiate sharing.

However, participants also identified a trade-off between the breadth of content exposure and the depth of understanding. They described AI support as exposing them to a wider range of content at the expense of understanding that content deeply.

\subsubsection{AI Support Eroding Engagement and Social Connection} \label{sec:findings-rq3-negative}

The challenges encountered when agent was involved in the sharing process could make the social exchange less natural and harder to sustain, especially in terms of ai-generated drafts. Participants further reflected on how such experiences might shape their sharing practices and willingness to engage over time, and ultimately affect their sense of interpersonal connection.

As discussed above, \textbf{unsatisfactory AI-generated drafts could discourage senders from sharing and recipients from reading or responding}. These challenges could thus hinder sharing at both the point of initiation and in its continuation, making it less likely that a sharing episode would develop into a sustained exchange. In particular, the discussion following a share could fail to continue effectively, as S2-5, who was interested in discussions and regularly checked them, noted.
\begin{quote}
\textit{``I actually feel like, from what I’ve seen, a lot of the discussions just kind of stop at... I don't feel like I’ve seen that many replies. I don't know, it just feels like a lot of times when I click on something that says there are replies, I go in and there’s actually only a question and no answer.''}
\end{quote}

However, many participants described obtaining feedback from others and engaging in meaningful discussion as important motivations for sharing, with some considering an ensuing in-depth exchange a measure of sharing success, like D1-S1. \quoteinline{I think you can really tell whether a share was successful by whether people actually keep the conversation going afterward.}.
\textbf{The interruption or loss of substance in these discussions was therefore discouraging for them}, which could further reduce their willingness to engage in sharing in the future.

Reduced willingness to share could accumulate, making it harder for sharing to unfold as participants had hoped. At the same time, such changes could shape how they participated in future exchanges. For example, S2-2 described becoming inclined to use AI when responding to content that appeared to be AI-generated.\quoteinline{I get all these notifications, but not a single one is from an actual person... Even if I were to reply, I’d probably just use AI to respond anyway.}
Thus, \textbf{even when the conversation continued, the exchange could feel less like an interaction involving genuine human participation}. Over time, this diminished sense of human involvement could make the relationship feel more distant. As D1-S2 mentioned, using AI to reply can make people feel more disconnected from the people they are talking to.
\begin{quote}
\textit{``It made me feel like I was more distant from my partner, because I wasn’t actually typing the messages myself. I felt like I wasn’t really part of the conversation, so it felt kind of distant and unreal. Yeah, it made me feel a little more disconnected from her.''}
\end{quote}

Beyond these experienced consequences, participants also anticipated that prolonged use of the agent might have effects that extend further into their everyday communication practices. D2-S4 suggested that repeatedly relying on an agent to facilitate sharing could gradually influence their own communication style.

\section{Discussion}

\subsection{Asymmetric Perceptions of AI-Assisted Sharing: The Role of Social Meaning}

\subsubsection{Interpreting Effort: Why Senders and Recipients View AI Assistance Differently} 
Participants generally viewed AI assistance more positively as senders than as recipients.
As senders, participants valued the agent for reducing the effort of sharing (Section~\ref{sec:findings-RQ2-positive}). As recipients, they found AI-generated messages could disrupt conversations (Section~\ref{sec:findings-RQ2-negative}). Beyond these specific difficulties, S2-1 expressed a broader reluctance to engage with AI-generated content: \quoteinline{I took a look and it was just so obviously AI-generated. Right... Sorry, don't want to respond.}

This asymmetry stems from how they interpreted the sender's effort in the sharing process differently. For senders, the effort of deciding what to share, composing the message, and sending it primarily represented a cost of sharing, although not necessarily experienced as a burden. For recipients, however, the effort they perceived from the sender carried additional social meaning, providing a cue to how much the sender was personally involved in the interaction and whether they were fulfilling their social responsibility~\cite{schilke2025disclosure}. When agent took over these tasks, senders perceived the reduced effort as increased efficiency and lower cost. However, once recipients knew or inferred that the agent had taken over, they could interpret the same reduction in effort as reduced personal investment and a lack of social responsibility~\cite{hohenstein2023consequences}. This interpretation could in turn shape their judgments of the other person and the relationship, resulting in stronger negative experiences.

\subsubsection{Signaling Interest: Why AI-Drafted Shares and Replies Are Perceived Differently}
\label{sec:discussion-asymmetric-draft}




During our interview analysis, we identified a pattern: \textbf{as recipients, participants were generally more receptive to AI-drafted sharing messages than to AI-drafted replies.} For example, S2-5 expressed this view directly.
\begin{quote}
Interviewer: \textit{``Do you feel like there’s a noticeable difference between someone using AI to write a caption and using AI to write a reply?''}

S2-5: \textit{``I think there is a difference. ... When it comes to replies, I feel like AI-generated replies do make me less inclined to respond.''}

\end{quote}
S2-10 similarly expressed the same view. To examine how widely this contrast appeared, we revisited all quotes in the interview scripts concerning the receipt of AI-assisted messages. Of the 43 quotes about receiving AI-drafted sharing messages, 20 were coded as positive and 23 as negative. By contrast, 62 of the 69 quotes about receiving AI-drafted replies were negative, with 1 positive, 2 conditional, and 4 mixed. This distribution further supported this pattern. To understand why recipients evaluated AI-drafted sharing messages and replies differently, we consider what social information is available to them at each stage of the sharing process.

For AI-assisted sharing initiation, our prototype primarily supported sharing existing material, such as webpages or media items, with optional accompanying text. The material itself provided clues about the sharer's interests, while choosing to send it to a particular recipient could signal an interest in interacting. Accompanying text could express the sharer's feelings or clarify their reasons for sharing, supplementing the cues already provided by the material and the sharing act. Therefore, even when the shared material was sent alongside AI-generated drafts, recipients could still recognize the sharer's intent. This supplementary role of accompanying text was reflected in the interviews, where many participants described routinely sharing links or short videos without explanation. In the Slack study, some recipients even appreciated AI-generated sharing drafts as summaries that reduced the effort needed to understand the shared material.

However, the situation is different when responding and sustaining further interaction. At this stage, participants viewed successful follow-up interaction as developing into a meaningful conversation (Section~\ref{sec:findings-rq3-negative}). For a reply to serve such purpose, it needed to do two things: demonstrate the responder’s engagement and contribute something that could be recognized as their own view, feeling, or reaction. AI-drafted replies could harm both: it could reduce the personal effort perceived in a response and make it harder for the recipient to determine whether the substance of a reply actually came from the responder. For example, when without AI involvement, D1-S1 preferred receiving a textual response over an emoji because it conveyed stronger engagement from the other person. Interestingly, this preference could reverse when AI was involved. S2-1 highlighted emoji reactions in Slack as preferable because they conveyed a more genuine reaction of the other person. Nevertheless, some participants still interpreted the choice to send an AI-drafted reply as a sign of willingness to engage. As S2-7 put it,\quoteinline{At least they see my post and they decide to reply to my post or not... Yeah, because they decided to present to me.} and D4-S8, \quoteinline{they could have chosen not to send anything.}

Taken together, these findings highlight an asymmetry between initiating a share and sustaining the interaction that follows. Recipients were more receptive to AI-drafted sharing messages than to AI-drafted replies: shared material and the act of sharing could signal interest in interacting even when the accompanying text was AI-drafted, whereas replies were expected to convey personal engagement and the responder’s own views or reactions.

\subsection{The Boundaries and Timing of Proactive Assistance in Sharing Scenario}

In our study, proactive functions only involved suggesting or reminding users and did not automatically execute on users’ behalf. Therefore, whether and how to act on a proactive prompt remained a decision for the user. Some participants viewed their ability to decide for themselves as preserving their autonomy, suggesting that proactivity itself was not inherently in tension with autonomy. As S2-10 described,
\begin{quote}
\textit{``Because it still gives me a lot of control as a user. Like, even if it pops up a suggestion, I can decide for myself whether I want to share it with the group. If I don't want to share that paper or post, I can just choose not to send it.''}
\end{quote}

However, retaining final decision-making power did not mean that users welcomed the agent’s input into every sharing decision. D4-S7 described a prompt that introduced a new sharing opportunity:
\quoteinline{It didn't really feel disruptive, because the content it generated itself became something to share. So it was basically just adding a new point of interest, rather than getting in the way of anything else.}
In contrast, S1-3 described a suggestion concerning an existing interaction as ``crossing the line''. Here, even offering a suggestion could be perceived as intruding on a decision the user regarded as their own.


Even when the agent’s involvement was considered appropriate, its usefulness depended on whether suggestions arrived in time to support sharing. Participants emphasized that sharing is time-sensitive, with a limited temporal window for supporting a sharing decision after users encounter content. As D1-S1 put it, \quoteinline{Maybe it scans through a bunch of posts and then suddenly suggests that a certain one would be good to share with someone, but by then you might have already scrolled past it.} Thus, even a suggestion within an acceptable scope of involvement could offer little support if it arrived after the relevant sharing opportunity had passed. We suggest that delayed prompts could also weaken perceived control if users experience them as reopening a sharing decision they consider settled.

\subsection{Perceived AI Involvement and Expectations for Disclosure}

Consistent with their negative reactions to AI-drafted replies (Section~\ref{sec:findings-RQ2-negative}), participants looked for signs of human participation in interactions where AI involvement was not explicitly labeled. In the Slack study, S2-1 identified emoji reactions as one such sign, since our agent could not add them: \quoteinline{Because at the time, I felt like after the share, some people would, like, react to it with an emoji. And usually, since the agent wouldn't react with emojis, those reactions were generally from the actual person.} 

While emoji reactions reliably indicated human participation in our Slack prototype, judgments based on message content were less reliable. Across both studies, participants described cues they associated with AI-generated messages, including complete and formal sentences, punctuation marks, and deviations from the sender’s usual speaking style. Yet these judgments were frequently mistaken. In the Slack study, cross-checking participants’ interview against telemetry revealed that they could be confident in their judgments while making errors in both directions: treating human-written messages as AI-generated and AI-generated messages as human-written. In the phone study, we therefore asked participants during the offboarding interview to guess whether their partner’s messages had been AI-generated, and every pair showed some degree of misjudgment. These cases suggest that the cues participants used to infer AI involvement were not necessarily reliable.

The down side of these judgments is that it could lead recipients to underestimate the sender’s personal effort. S2-3 and S2-7 put substantial effort into shaping their replies by prompting the AI with their own ideas and revising its drafts. They consequently felt that the resulting messages were their own. Yet other participants perceived these replies as AI-generated and therefore did not respond or continue the discussion. In these cases, perceived AI involvement obscured the human effort behind the messages.

These mismatches between senders’ effort and recipients’ perceptions raise questions about whether and when AI involvement should be disclosed. Participants offered different perspectives on this issue: as senders, they considered AI-assisted drafts that they had substantially revised not to require disclosure; as recipients, they expected senders to make the content ``indistinguishable'' and did not expect explicit disclosure when AI involvement could not be recognized. This is consistent with their earlier differences in how they valued agent participation in sharing: senders focused more on the effort they themselves contributed, whereas recipients focused more on the human participation they could infer from the messages they received. Neither perspective treated disclosure as an absolute requirement. This may suggest that, for both sides, the smooth and natural progression of communication remains an important consideration in sustaining sharing and obtaining the meaning they expect from it.



\subsection{Limitation and Future Works}

%

First, although our phone-based prototype was designed for daily sharing scenarios, the proactive N1 suggestions was still limited to link-based online content. Future work could incorporate richer contextual signals, such as photo libraries, wearable sensing, or ego-centric data from wearable devices such as smart glasses, to help agents identify meaningful moments in everyday life that may be worth sharing. This design may also contribute to our finding that recipients were relatively accepting of AI-generated sharing drafts (Section~\ref{sec:discussion-asymmetric-draft}). With richer contextual information, agents could further identify and initiate sharing of personal experiences, potentially as sharing form-factors that only involves text-only description to personal experience, where AI involvement may carry greater implications for how recipients interpret the meaning and authenticity of sharing. Future work should examine these forms of sharing and reassess recipients' perceptions of AI involvement. 

Second, our four-day/six-day deployment limited our observation to short-term experiences, while participants' expressed longer-term envision were based on this initial use. In addition, the daily minimum requirements for using features and engaging in sharing or replying may have prompted interactions that would not otherwise have occurred, potentially introducing pressure to share or respond. Future longitudinal studies could examine how sustained use of an AI sharing assistant affects sharing practices, reliance on proactive assistance, and perceptions of AI involvement over time, while observing how people naturally incorporate such assistance into their everyday sharing practices without prescribed interaction requirements.

Other factors, such as AI output quality, message purpose, and study tasks, may also have contributed to participants' reactions, suggesting that personal effort is not the only explanation for our findings.

\section{Conclusion}

We investigated AI support across the sharing stages from the perspectives of both sharers and recipients. Study~1 elicited 19 participants’ expectations through design-workbook interviews and guided the development of two prototypes for work-related Slack sharing and everyday mobile sharing. In Study~2, 11 participants used the Slack prototype for six days, while five dyads used the mobile prototype for four days. Our joint analysis on interview data examined participants' envision about sharing agents, how they experienced assistance, and the changes they perceived or anticipated in their interactions. Our discussion revealed asymmetries: recipients evaluated AI-drafted sharing messages more positively than AI-drafted replies. This contrast reflects different ways of signaling interest: sharing itself could convey a willingness to interact, whereas replies were expected to express personal engagement and the responder’s own views. We envision this work contributes to HCI research on social agents by situating AI assistance within the everyday social practices and relationships it may shape.

\section{Declaration}

\subsection{Ethics and Data Management}
\label{sec:ethics}
The study was reviewed and approved by our university Institutional Review Board (IRB). Participants in both deployments provided informed consent before enrollment and were informed about the data collected during each study.

During deployment, screen content or allowed webpages were transmitted to Azure for model inference, interaction with our Slack App were recorded as telemetries on our backend server, and the rest of the produced data were saved as local telemetries only on the participants' local devices. During off-boarding, we collected an archive of the agent's stored data, including local telemetries, raw message content, together with interview materials such as typed notes, participant episode tags, uploaded screenshots, and Turing judgments. These materials were stored in encrypted research infrastructure with access limited to the research team and will be deleted after publication of this paper. Interviews were audio-recorded and transcribed.

\subsection{Use of Artificial Intelligence}

Several AI tools were used in the preparation of this work, in each case under the direction and review of the authors. (1) LLM-based coding agents, such as Codex or Claude Code, were used to iterate on substantial portions of the study's codebase for both prototypes; the authors specified all functionality and reviewed, tested, and validated the code before deployment to participants. (2) AI-based image generation and design tools were used to create individual figure components, including generated imagery and SVG graphics; the figures themselves were composed and designed by the authors from these components inside Figma. (3) AI tools were also used to translate interview materials between the languages of the participants and the research team, and (4) to assist with parts of the writing of this manuscript; all AI-assisted text was reviewed and edited by the authors, who take full responsibility for the final content. 

All ideas, analyses, and findings are the authors' own, developed through weeks of hand-labeling the interview data and discussion among the authors.

\begin{acks}
To Robert, for the bagels and explaining CMYK and color spaces.
\end{acks}

\bibliographystyle{ACM-Reference-Format}
\bibliography{sample-base}

@inproceedings{tsai2026dating,
	address = {Singapore , Singapore},
	title = {Not {Too} {Early}, {Not} {All} at {Once}: {Design} {Tensions} in {AI}-{Mediated} {Self}-{Disclosure} in {Online} {Dating}},
	isbn = {9798400725630},
	shorttitle = {Not {Too} {Early}, {Not} {All} at {Once}},
	url = {https://dl.acm.org/doi/10.1145/3800645.3812961},
	doi = {10.1145/3800645.3812961},
	language = {en},
	urldate = {2026-09-08},
	booktitle = {Proceedings of the 2026 {Designing} {Interactive} {Systems} {Conference}},
	publisher = {ACM},
	author = {Tsai, Pei-Hua and Zhang, Tianyi and Poh, Emran and Tang, Anthony and Chang, Yung-Ju},
	month = jun,
	year = {2026},
	pages = {4949--4960},
}

@inproceedings{jiang2026scaffolded,
	address = {Barcelona Spain},
	title = {Scaffolded {Vulnerability}: {Chatbot}-{Mediated} {Reciprocal} {Self}-{Disclosure} and {Need}-{Supportive} {Interaction} in {Couples}},
	isbn = {9798400722783},
	shorttitle = {Scaffolded {Vulnerability}},
	url = {https://dl.acm.org/doi/10.1145/3772318.3791370},
	doi = {10.1145/3772318.3791370},
	language = {en},
	urldate = {2026-09-08},
	booktitle = {Proceedings of the 2026 {CHI} {Conference} on {Human} {Factors} in {Computing} {Systems}},
	publisher = {ACM},
	author = {Jiang, Zhuoqun and Yeo, ShunYi and Herremans, Dorien and Tangi Perrault, Simon},
	month = apr,
	year = {2026},
	pages = {1--39},
}

@inproceedings{chow2025watercooler,
	address = {Yokohama Japan},
	title = {Beyond the {Watercooler}: {Designing} for {Computer}-{Mediated} {Self}-{Disclosure} among {Work} {Colleagues}},
	isbn = {9798400713941},
	shorttitle = {Beyond the {Watercooler}},
	url = {https://dl.acm.org/doi/10.1145/3706598.3713550},
	doi = {10.1145/3706598.3713550},
	language = {en},
	urldate = {2026-09-08},
	booktitle = {Proceedings of the 2025 {CHI} {Conference} on {Human} {Factors} in {Computing} {Systems}},
	publisher = {ACM},
	author = {Chow, Kevin and McGrenere, Joanna and Fritz, Thomas and Puente, Lucas L and Massimi, Michael},
	month = apr,
	year = {2025},
	pages = {1--21},
}

@inproceedings{wang2011regret,
	address = {Pittsburgh Pennsylvania},
	title = {"{I} regretted the minute {I} pressed share": a qualitative study of regrets on {Facebook}},
	isbn = {9781450309110},
	shorttitle = {"{I} regretted the minute {I} pressed share"},
	url = {https://dl.acm.org/doi/10.1145/2078827.2078841},
	doi = {10.1145/2078827.2078841},
	language = {en},
	urldate = {2026-09-08},
	booktitle = {Proceedings of the {Seventh} {Symposium} on {Usable} {Privacy} and {Security}},
	publisher = {ACM},
	author = {Wang, Yang and Norcie, Gregory and Komanduri, Saranga and Acquisti, Alessandro and Leon, Pedro Giovanni and Cranor, Lorrie Faith},
	month = jul,
	year = {2011},
	pages = {1--16},
}

@inproceedings{sleeper2013post,
	address = {San Antonio Texas USA},
	title = {The post that wasn't: exploring self-censorship on facebook},
	isbn = {9781450313315},
	shorttitle = {The post that wasn't},
	url = {https://dl.acm.org/doi/10.1145/2441776.2441865},
	doi = {10.1145/2441776.2441865},
	language = {en},
	urldate = {2026-09-08},
	booktitle = {Proceedings of the 2013 conference on {Computer} supported cooperative work},
	publisher = {ACM},
	author = {Sleeper, Manya and Balebako, Rebecca and Das, Sauvik and McConahy, Amber Lynn and Wiese, Jason and Cranor, Lorrie Faith},
	month = feb,
	year = {2013},
	pages = {793--802},
}

@article{marwick2011imagined,
	title = {I tweet honestly, {I} tweet passionately: {Twitter} users, context collapse, and the imagined audience},
	volume = {13},
	issn = {1461-4448, 1461-7315},
	shorttitle = {I tweet honestly, {I} tweet passionately},
	url = {https://journals.sagepub.com/doi/10.1177/1461444810365313},
	doi = {10.1177/1461444810365313},
	language = {en},
	number = {1},
	urldate = {2026-09-08},
	journal = {New Media \& Society},
	author = {Marwick, Alice E. and Boyd, Danah},
	month = feb,
	year = {2011},
	pages = {114--133},
}

@article{ostendorf2022tsdd,
	title = {Theoretical conceptualization of online privacy-related decision making – {Introducing} the tripartite self-disclosure decision model},
	volume = {13},
	issn = {1664-1078},
	url = {https://www.frontiersin.org/articles/10.3389/fpsyg.2022.996512/full},
	doi = {10.3389/fpsyg.2022.996512},
	urldate = {2026-09-08},
	journal = {Frontiers in Psychology},
	author = {Ostendorf, Sina and Brand, Matthias},
	month = oct,
	year = {2022},
	pages = {996512},
}

@article{chaudoir2010dpm,
	title = {The disclosure processes model: {Understanding} disclosure decision making and postdisclosure outcomes among people living with a concealable stigmatized identity.},
	volume = {136},
	issn = {1939-1455, 0033-2909},
	shorttitle = {The disclosure processes model},
	url = {https://doi.apa.org/doi/10.1037/a0018193},
	doi = {10.1037/a0018193},
	language = {en},
	number = {2},
	urldate = {2026-09-08},
	journal = {Psychological Bulletin},
	author = {Chaudoir, Stephenie R. and Fisher, Jeffrey D.},
	month = mar,
	year = {2010},
	pages = {236--256},
}

@article{omarzu2000ddm,
	title = {A {Disclosure} {Decision} {Model}: {Determining} {How} and {When} {Individuals} {Will} {Self}-{Disclose}},
	volume = {4},
	copyright = {https://journals.sagepub.com/page/policies/text-and-data-mining-license},
	issn = {1088-8683, 1532-7957},
	shorttitle = {A {Disclosure} {Decision} {Model}},
	url = {https://journals.sagepub.com/doi/10.1207/S15327957PSPR0402_05},
	doi = {10.1207/S15327957PSPR0402_05},
	language = {en},
	number = {2},
	urldate = {2026-09-08},
	journal = {Personality and Social Psychology Review},
	author = {Omarzu, Julia},
	month = may,
	year = {2000},
	pages = {174--185},
}

@book{derlega_self-disclosure_1993,
	address = {Newbury Park},
	series = {Sage series on close relationships},
	title = {Self-disclosure},
	isbn = {9780803939554 9780803939547},
	language = {eng},
	publisher = {Sage Publications},
	editor = {Derlega, Valerian John and Metts, Sandra and Petronio, Sandra},
	year = {1993},
}

@article{andalibi2020disclosure,
	title = {Disclosure, {Privacy}, and {Stigma} on {Social} {Media}: {Examining} {Non}-{Disclosure} of {Distressing} {Experiences}},
	volume = {27},
	issn = {1073-0516, 1557-7325},
	shorttitle = {Disclosure, {Privacy}, and {Stigma} on {Social} {Media}},
	url = {https://dl.acm.org/doi/10.1145/3386600},
	doi = {10.1145/3386600},
	language = {en},
	number = {3},
	urldate = {2026-09-08},
	journal = {ACM Transactions on Computer-Human Interaction},
	author = {Andalibi, Nazanin},
	month = jun,
	year = {2020},
	pages = {1--43},
}

@inproceedings{andalibi2018announcing,
	address = {Montreal QC Canada},
	title = {Announcing {Pregnancy} {Loss} on {Facebook}: {A} {Decision}-{Making} {Framework} for {Stigmatized} {Disclosures} on {Identified} {Social} {Network} {Sites}},
	isbn = {9781450356206},
	shorttitle = {Announcing {Pregnancy} {Loss} on {Facebook}},
	url = {https://dl.acm.org/doi/10.1145/3173574.3173732},
	doi = {10.1145/3173574.3173732},
	language = {en},
	urldate = {2026-09-08},
	booktitle = {Proceedings of the 2018 {CHI} {Conference} on {Human} {Factors} in {Computing} {Systems}},
	publisher = {ACM},
	author = {Andalibi, Nazanin and Forte, Andrea},
	month = apr,
	year = {2018},
	pages = {1--14},
}

@inproceedings{lubars2019delegability,
	title = {Ask not what {AI} can do, but what {AI} should do: {Towards} a framework of task delegability},
	volume = {32},
	url = {https://proceedings.neurips.cc/paper_files/paper/2019/file/d67d8ab4f4c10bf22aa353e27879133c-Paper.pdf},
	booktitle = {Advances in {Neural} {Information} {Processing} {Systems}},
	publisher = {Curran Associates, Inc.},
	author = {Lubars, Brian and Tan, Chenhao},
	editor = {Wallach, H. and Larochelle, H. and Beygelzimer, A. and Alché-Buc, F. d' and Fox, E. and Garnett, R.},
	year = {2019},
}

@misc{aidelegates2024,
	title = {{AI} {Delegates} with a {Dual} {Focus}: {Ensuring} {Privacy} and {Strategic} {Self}-{Disclosure}},
	copyright = {arXiv.org perpetual, non-exclusive license},
	shorttitle = {{AI} {Delegates} with a {Dual} {Focus}},
	url = {https://arxiv.org/abs/2409.17642},
	doi = {10.48550/ARXIV.2409.17642},
	urldate = {2026-09-08},
	publisher = {arXiv},
	author = {Zhang, Zhiyang and Chen, Xi and Yang, Fangkai and Qin, Xiaoting and Du, Chao and Cheng, Xi and Liu, Hangxin and Lin, Qingwei and Rajmohan, Saravan and Zhang, Dongmei},
	year = {2024},
}

@misc{guo2025notmyagent,
	title = {Not {My} {Agent}, {Not} {My} {Boundary}? {Elicitation} of {Personal} {Privacy} {Boundaries} in {AI}-{Delegated} {Information} {Sharing}},
	copyright = {Creative Commons Attribution Share Alike 4.0 International},
	shorttitle = {Not {My} {Agent}, {Not} {My} {Boundary}?},
	url = {https://arxiv.org/abs/2509.21712},
	doi = {10.48550/ARXIV.2509.21712},
	urldate = {2026-09-08},
	publisher = {arXiv},
	author = {Guo, Bingcan and Xu, Eryue and Zhang, Zhiping and Li, Tianshi},
	year = {2025},
}

@inproceedings{morris2025ghosts,
	address = {Yokohama Japan},
	title = {Generative {Ghosts}: {Anticipating} {Benefits} and {Risks} of {AI} {Afterlives}},
	isbn = {9798400713941},
	shorttitle = {Generative {Ghosts}},
	url = {https://dl.acm.org/doi/10.1145/3706598.3713758},
	doi = {10.1145/3706598.3713758},
	language = {en},
	urldate = {2026-09-08},
	booktitle = {Proceedings of the 2025 {CHI} {Conference} on {Human} {Factors} in {Computing} {Systems}},
	publisher = {ACM},
	author = {Morris, Meredith Ringel and Brubaker, Jed R.},
	month = apr,
	year = {2025},
	pages = {1--14},
}

@inproceedings{hwang2024voice,
	address = {Copenhagen Denmark},
	title = {In {Whose} {Voice}?: {Examining} {AI} {Agent} {Representation} of {People} in {Social} {Interaction} through {Generative} {Speech}},
	isbn = {9798400705830},
	shorttitle = {In {Whose} {Voice}?},
	url = {https://dl.acm.org/doi/10.1145/3643834.3661555},
	doi = {10.1145/3643834.3661555},
	language = {en},
	urldate = {2026-09-08},
	booktitle = {Designing {Interactive} {Systems} {Conference}},
	publisher = {ACM},
	author = {Hwang, Angel Hsing-Chi and Siy, John Oliver and Shelby, Renee and Lentz, Alison},
	month = jul,
	year = {2024},
	pages = {224--245},
}

@article{liu2026clones,
	title = {Social {Media} {Clones}: {Exploring} the {Impact} of {Social} {Delegation} with {AI} {Clones} through a {Design} {Workbook} {Study} {CSCW036}},
	volume = {10},
	issn = {2573-0142},
	shorttitle = {Social {Media} {Clones}},
	url = {https://dl.acm.org/doi/10.1145/3788072},
	doi = {10.1145/3788072},
	language = {en},
	number = {2},
	urldate = {2026-09-08},
	journal = {Proceedings of the ACM on Human-Computer Interaction},
	author = {Liu, Jackie and Shirvani, Mehrnoosh and Hong, Hwajung and Kim, Ig-Jae and Yoon, Dongwook},
	month = apr,
	year = {2026},
	pages = {1--31},
}

@inproceedings{navajas2026video,
	address = {Barcelona Spain},
	title = {Through the {Looking}-{Glass}: {AI}-{Mediated} {Video} {Communication} {Reduces} {Trust} and {Confidence} in {Judgement}},
	isbn = {9798400722783},
	shorttitle = {Through the {Looking}-{Glass}},
	url = {https://dl.acm.org/doi/10.1145/3772318.3790845},
	doi = {10.1145/3772318.3790845},
	language = {en},
	urldate = {2026-09-08},
	booktitle = {Proceedings of the 2026 {CHI} {Conference} on {Human} {Factors} in {Computing} {Systems}},
	publisher = {ACM},
	author = {Navajas Fernández, Nelson and Hancock, Jeff and Jakesch, Maurice},
	month = apr,
	year = {2026},
	pages = {1--19},
}

@article{sahebi2026penalty,
	title = {The {AI} penalty and disclosure paradox: {Trust}, authenticity and knowledge uptake in {AI}-mediated communication},
	volume = {8},
	issn = {29498821},
	shorttitle = {The {AI} penalty and disclosure paradox},
	url = {https://linkinghub.elsevier.com/retrieve/pii/S2949882126000551},
	doi = {10.1016/j.chbah.2026.100304},
	language = {en},
	urldate = {2026-09-08},
	journal = {Computers in Human Behavior: Artificial Humans},
	author = {Sahebi, Siavosh and Formosa, Paul and Bankins, Sarah},
	month = may,
	year = {2026},
	pages = {100304},
}

@article{schilke2025disclosure,
	title = {The transparency dilemma: {How} {AI} disclosure erodes trust},
	volume = {188},
	issn = {07495978},
	shorttitle = {The transparency dilemma},
	url = {https://linkinghub.elsevier.com/retrieve/pii/S0749597825000172},
	doi = {10.1016/j.obhdp.2025.104405},
	language = {en},
	urldate = {2026-09-08},
	journal = {Organizational Behavior and Human Decision Processes},
	author = {Schilke, Oliver and Reimann, Martin},
	month = may,
	year = {2025},
	pages = {104405},
}

@inproceedings{jakesch2019ai,
	address = {Glasgow Scotland Uk},
	title = {{AI}-{Mediated} {Communication}: {How} the {Perception} that {Profile} {Text} was {Written} by {AI} {Affects} {Trustworthiness}},
	isbn = {9781450359702},
	shorttitle = {{AI}-{Mediated} {Communication}},
	url = {https://dl.acm.org/doi/10.1145/3290605.3300469},
	doi = {10.1145/3290605.3300469},
	language = {en},
	urldate = {2026-09-08},
	booktitle = {Proceedings of the 2019 {CHI} {Conference} on {Human} {Factors} in {Computing} {Systems}},
	publisher = {ACM},
	author = {Jakesch, Maurice and French, Megan and Ma, Xiao and Hancock, Jeffrey T. and Naaman, Mor},
	month = may,
	year = {2019},
	pages = {1--13},
}

@article{meng2025support,
	title = {{AI}-mediated social support: the prospect of human–{AI} collaboration},
	volume = {30},
	copyright = {https://creativecommons.org/licenses/by/4.0/},
	issn = {1083-6101},
	shorttitle = {{AI}-mediated social support},
	url = {https://academic.oup.com/jcmc/article/doi/10.1093/jcmc/zmaf013/8200809},
	doi = {10.1093/jcmc/zmaf013},
	language = {en},
	number = {4},
	urldate = {2026-09-08},
	journal = {Journal of Computer-Mediated Communication},
	author = {Meng, Jingbo and Zhang, Renwen and Qin, Jiaqi and Lee, Yu-Jen and Lee, Yi-Chieh},
	editor = {Ellison, Nicole},
	month = may,
	year = {2025},
	pages = {zmaf013},
}

@article{hohenstein2023consequences,
	title = {Artificial intelligence in communication impacts language and social relationships},
	volume = {13},
	issn = {2045-2322},
	url = {https://www.nature.com/articles/s41598-023-30938-9},
	doi = {10.1038/s41598-023-30938-9},
	language = {en},
	number = {1},
	urldate = {2026-09-08},
	journal = {Scientific Reports},
	author = {Hohenstein, Jess and Kizilcec, Rene F. and DiFranzo, Dominic and Aghajari, Zhila and Mieczkowski, Hannah and Levy, Karen and Naaman, Mor and Hancock, Jeffrey and Jung, Malte F.},
	month = apr,
	year = {2023},
	pages = {5487},
}

@inproceedings{fu2024selfperception,
	address = {Honolulu HI USA},
	title = {From {Text} to {Self}: {Users}’ {Perception} of {AIMC} {Tools} on {Interpersonal} {Communication} and {Self}},
	isbn = {9798400703300},
	shorttitle = {From {Text} to {Self}},
	url = {https://dl.acm.org/doi/10.1145/3613904.3641955},
	doi = {10.1145/3613904.3641955},
	language = {en},
	urldate = {2026-09-08},
	booktitle = {Proceedings of the {CHI} {Conference} on {Human} {Factors} in {Computing} {Systems}},
	publisher = {ACM},
	author = {Fu, Yue and Foell, Sami and Xu, Xuhai and Hiniker, Alexis},
	month = may,
	year = {2024},
	pages = {1--17},
}

@inproceedings{chen2025collabentry,
	address = {Yokohama Japan},
	title = {Investigating {Context}-{Aware} {Collaborative} {Text} {Entry} on {Smartphones} using {Large} {Language} {Models}},
	isbn = {9798400713941},
	url = {https://dl.acm.org/doi/10.1145/3706598.3713944},
	doi = {10.1145/3706598.3713944},
	language = {en},
	urldate = {2026-09-08},
	booktitle = {Proceedings of the 2025 {CHI} {Conference} on {Human} {Factors} in {Computing} {Systems}},
	publisher = {ACM},
	author = {Chen, Weihao and Shi, Yuanchun and Wang, Yukun and Shi, Weinan and Chen, Meizhu and Gao, Cheng and Mei, Yu and Zhu, Yeshuang and Zhang, Jinchao and Yu, Chun},
	month = apr,
	year = {2025},
	pages = {1--20},
}

@article{mieczkowski2021smartreply,
	title = {{AI}-{Mediated} {Communication}: {Language} {Use} and {Interpersonal} {Effects} in a {Referential} {Communication} {Task}},
	volume = {5},
	issn = {2573-0142},
	shorttitle = {{AI}-{Mediated} {Communication}},
	url = {https://dl.acm.org/doi/10.1145/3449091},
	doi = {10.1145/3449091},
	language = {en},
	number = {CSCW1},
	urldate = {2026-09-08},
	journal = {Proceedings of the ACM on Human-Computer Interaction},
	author = {Mieczkowski, Hannah and Hancock, Jeffrey T. and Naaman, Mor and Jung, Malte and Hohenstein, Jess},
	month = apr,
	year = {2021},
	pages = {1--14},
}

@article{hancock2020aimc,
	title = {{AI}-{Mediated} {Communication}: {Definition}, {Research} {Agenda}, and {Ethical} {Considerations}},
	volume = {25},
	copyright = {https://academic.oup.com/journals/pages/open\_access/funder\_policies/chorus/standard\_publication\_model},
	issn = {1083-6101},
	shorttitle = {{AI}-{Mediated} {Communication}},
	url = {https://academic.oup.com/jcmc/article/25/1/89/5714020},
	doi = {10.1093/jcmc/zmz022},
	language = {en},
	number = {1},
	urldate = {2026-09-08},
	journal = {Journal of Computer-Mediated Communication},
	author = {Hancock, Jeffrey T and Naaman, Mor and Levy, Karen},
	month = mar,
	year = {2020},
	pages = {89--100},
}

@article{walther1992sip,
	title = {Interpersonal {Effects} in {Computer}-{Mediated} {Interaction}: {A} {Relational} {Perspective}},
	volume = {19},
	copyright = {https://journals.sagepub.com/page/policies/text-and-data-mining-license},
	issn = {0093-6502, 1552-3810},
	shorttitle = {Interpersonal {Effects} in {Computer}-{Mediated} {Interaction}},
	url = {https://journals.sagepub.com/doi/10.1177/009365092019001003},
	doi = {10.1177/009365092019001003},
	language = {en},
	number = {1},
	urldate = {2026-09-08},
	journal = {Communication Research},
	author = {Walther, Joseph B.},
	month = feb,
	year = {1992},
	pages = {52--90},
}

@inproceedings{andalibi2017sensitive,
  title={Sensitive self-disclosures, responses, and social support on Instagram: The case of\# depression},
  author={Andalibi, Nazanin and Ozturk, Pinar and Forte, Andrea},
  booktitle={Proceedings of the 2017 ACM conference on computer supported cooperative work and social computing},
  pages={1485--1500},
  year={2017}
}

@inproceedings{niu2026creating,
  title={Creating Disability Story Videos with Generative AI: Motivation, Expression, and Sharing},
  author={Niu, Shuo and Clements, Dylan and Kim, Hyungsin},
  booktitle={Proceedings of the 2026 CHI Conference on Human Factors in Computing Systems},
  pages={1--16},
  year={2026}
}

@inproceedings{zhang2026emotiv,
  title={EmotiV: Exploring Automatic Emotion Sharing through Facial Expression Recognition (FER) for Online Co-Watching},
  author={Zhang, Yusen and Ho, Edmond SL and Ding, Xianghua},
  booktitle={Proceedings of the 2026 CHI Conference on Human Factors in Computing Systems},
  pages={1--14},
  year={2026}
}

@article{wang2026egointrospect,
  title={EgoIntrospect: An Egocentric Dataset and Benchmark for User-Centric Internal State Reasoning},
  author={Wang, Zeyu and Liu, Chang and Tjitrahardja, Eduardus and Wang, Yuntao and Pavlov, Borislav and Gou, Fangfei and Davila, Jose Manuel and Shi, Dai and Xu, Ran and Pan, Yue and others},
  journal={arXiv preprint arXiv:2605.17262},
  year={2026}
}

@article{achiam2023gpt,
  title={Gpt-4 technical report},
  author={Achiam, Josh and Adler, Steven and Agarwal, Sandhini and Ahmad, Lama and Akkaya, Ilge and Aleman, Florencia Leoni and Almeida, Diogo and Altenschmidt, Janko and Altman, Sam and Anadkat, Shyamal and others},
  journal={arXiv preprint arXiv:2303.08774},
  year={2023}
}

@article{wang2024g,
  title={G-VOILA: gaze-facilitated information querying in daily scenarios},
  author={Wang, Zeyu and Shi, Yuanchun and Wang, Yuntao and Yao, Yuchen and Yan, Kun and Wang, Yuhan and Ji, Lei and Xu, Xuhai and Yu, Chun},
  journal={Proceedings of the ACM on Interactive, Mobile, Wearable and Ubiquitous Technologies},
  volume={8},
  number={2},
  pages={1--33},
  year={2024},
  publisher={ACM New York, NY, USA}
}

@inproceedings{li2025satori,
  title={Satori: Towards Proactive AR Assistant with Belief-Desire-Intention User Modeling},
  author={Li, Chenyi and Wu, Guande and Chan, Gromit Yeuk-Yin and Turakhia, Dishita Gdi and Castelo Quispe, Sonia and Li, Dong and Welch, Leslie and Silva, Claudio and Qian, Jing},
  booktitle={Proceedings of the 2025 CHI Conference on Human Factors in Computing Systems},
  pages={1--24},
  year={2025}
}

@inproceedings{lee2024deepfakes,
  title={Deepfakes, phrenology, surveillance, and more! a taxonomy of ai privacy risks},
  author={Lee, Hao-Ping and Yang, Yu-Ju and Von Davier, Thomas Serban and Forlizzi, Jodi and Das, Sauvik},
  booktitle={Proceedings of the 2024 CHI Conference on Human Factors in Computing Systems},
  pages={1--19},
  year={2024}
}

@inproceedings{oh2024better,
  title={Better to ask than assume: Proactive voice assistants’ communication strategies that respect user agency in a smart home environment},
  author={Oh, Jeesun and Kim, Wooseok and Kim, Sungbae and Im, Hyeonjeong and Lee, Sangsu},
  booktitle={Proceedings of the 2024 CHI Conference on Human Factors in Computing Systems},
  pages={1--17},
  year={2024}
}

@article{fu2025should,
  title={Should ChatGPT write your breakup text? Exploring the role of AI in relationship dissolution},
  author={Fu, Yue and Chen, Yixin and Gomes Da Costa Lai, Zelia and Hiniker, Alexis},
  journal={Proceedings of the ACM on Human-Computer Interaction},
  volume={9},
  number={7},
  pages={1--31},
  year={2025},
  publisher={ACM New York, NY, USA}
}

@inproceedings{shaikh2024rehearsal,
  title={Rehearsal: Simulating conflict to teach conflict resolution},
  author={Shaikh, Omar and Chai, Valentino Emil and Gelfand, Michele and Yang, Diyi and Bernstein, Michael S},
  booktitle={Proceedings of the 2024 CHI Conference on Human Factors in Computing Systems},
  pages={1--20},
  year={2024}
}

@inproceedings{chen2025maintaining,
  title={Maintaining" Balanced" Conflict: Proactive Intervention Strategies of AI Voice Agents in Online Collaboration of Temporary Design Teams},
  author={Chen, XinHui and Yuan, Xiang and Zhang, Hui and Zheng, Ruixiao and Wei, Wanyi},
  booktitle={Proceedings of the 2025 CHI Conference on Human Factors in Computing Systems},
  pages={1--19},
  year={2025}
}

@inproceedings{parmar2026overload,
  title={From Overload to Convergence: Supporting Multi-Issue Human--AI Negotiation with Bayesian Visualization},
  author={Parmar, Mehul and Silpasuwanchai, Chaklam},
  booktitle={Proceedings of the 2026 CHI Conference on Human Factors in Computing Systems},
  pages={1--20},
  year={2026}
}

@inproceedings{houtti2025observe,
  title={Observe, ask, intervene: Designing AI agents for more inclusive meetings},
  author={Houtti, Mo and Zhou, Moyan and Terveen, Loren and Chancellor, Stevie},
  booktitle={Proceedings of the 2025 CHI Conference on Human Factors in Computing Systems},
  pages={1--18},
  year={2025}
}

@book{saldana_coding_2025,
  author    = {Salda{\~n}a, Johnny},
  title     = {The Coding Manual for Qualitative Researchers},
  edition   = {5},
  year      = {2025},
  publisher = {SAGE Publications Ltd},
  doi       = {10.4135/9781036235611}
}

@article{schiaffino2004user,
  title={User-interface agent interaction: personalization issues},
  author={Schiaffino, Silvia and Amandi, Alejandro},
  journal={International Journal of Human-Computer Studies},
  volume={60},
  number={1},
  pages={129--148},
  year={2004},
  publisher={Elsevier},
  doi={10.1016/j.ijhcs.2003.09.003}
}

@article{schiaffino2006polite,
  title={Polite Personal Agent},
  author={Schiaffino, Silvia and Amandi, Anal{\'\i}a},
  journal={IEEE Intelligent Systems},
  volume={21},
  number={1},
  pages={12--19},
  year={2006},
  publisher={IEEE},
  doi={10.1109/MIS.2006.15}
}

@article{malhotra2004iuipc,
	title = {Internet {Users}' {Information} {Privacy} {Concerns} ({IUIPC}): {The} {Construct}, the {Scale}, and a {Causal} {Model}},
	volume = {15},
	issn = {1047-7047, 1526-5536},
	shorttitle = {Internet {Users}' {Information} {Privacy} {Concerns} ({IUIPC})},
	url = {https://pubsonline.informs.org/doi/10.1287/isre.1040.0032},
	doi = {10.1287/isre.1040.0032},
	language = {en},
	number = {4},
	urldate = {2026-09-11},
	journal = {Information Systems Research},
	author = {Malhotra, Naresh K. and Kim, Sung S. and Agarwal, James},
	month = dec,
	year = {2004},
	pages = {336--355},
}

@article{gosling2003tipi,
	title = {A very brief measure of the {Big}-{Five} personality domains},
	volume = {37},
	copyright = {https://www.elsevier.com/tdm/userlicense/1.0/},
	issn = {00926566},
	url = {https://linkinghub.elsevier.com/retrieve/pii/S0092656603000461},
	doi = {10.1016/S0092-6566(03)00046-1},
	language = {en},
	number = {6},
	urldate = {2026-09-11},
	journal = {Journal of Research in Personality},
	author = {Gosling, Samuel D and Rentfrow, Peter J and Swann, William B},
	month = dec,
	year = {2003},
	pages = {504--528},
}

@inproceedings{xu2026ai,
  title={AI as an agent and collaborative space: Exploring the role of generative AI in small group synchronous and asynchronous collaborative dynamics},
  author={Xu, Haowei and Kharrufa, Ahmed and Solaiman, Ellis and Vlachokyriakos, Vasilis},
  booktitle={Proceedings of the 2026 CHI Conference on Human Factors in Computing Systems},
  year={2026},
  doi={10.1145/3772318.3791087}
}

@inproceedings{chen2026aiming,
  title={(AI)ming For Harmony: Designing Future AI Teammates for Human Conflict Resolution},
  author={Chen, Yingting and Seitz, Julia and Nguyen, An My Binh and Cheng, Shuyi},
  booktitle={Proceedings of the 2026 Designing Interactive Systems Conference},
  year={2026},
  pages={3708--3730},
  doi={10.1145/3800645.3813066}
}

@InProceedings{pmlr-v235-bianchi24a,
  title = {How Well Can {LLM}s Negotiate? {N}egotiation{A}rena Platform and Analysis},
  author = {Bianchi, Federico and Chia, Patrick John and Yuksekgonul, Mert and Tagliabue, Jacopo and Jurafsky, Dan and Zou, James},
  booktitle = {Proceedings of the 41st International Conference on Machine Learning},
  pages = {3935--3951},
  year = {2024},
  editor = {Salakhutdinov, Ruslan and Kolter, Zico and Heller, Katherine and Weller, Adrian and Oliver, Nuria and Scarlett, Jonathan and Berkenkamp, Felix},
  volume = {235},
  series = {Proceedings of Machine Learning Research},
  month = {21--27 Jul},
  publisher = {PMLR},
}

@inproceedings{cowan_help_2017,
  title={What Can I Help You With?: Infrequent Users' Experiences of Intelligent Personal Assistants},
  author={Cowan, Benjamin R. and Pantidi, Nadia and Coyle, David and Morrissey, Bree and Clarke, Peter and Al-Shehri, Sarah and Earley, David and Bandeira, Nuno},
  booktitle={Proceedings of the 19th International Conference on Human-Computer Interaction with Mobile Devices and Services},
  pages={43:1--43:12},
  year={2017},
  publisher={Association for Computing Machinery},
  doi={10.1145/3098279.3098539}
}

\appendix

\section{Study 1 Pre-Interview Questionnaire}
\label{app:survey}

Candidates completed a bilingual web questionnaire before the interview; the form introduced itself as taking about five minutes and as helping the researchers understand the candidate's sharing style so that responses could be grouped. Every item appeared in both English and Chinese; the English wording is reproduced below. All items were required except the two sign-up items at the end. Items 18--27 are the Ten-Item Personality Inventory (TIPI)~\cite{gosling2003tipi}, reproduced verbatim, and items 28--30 are the Control subscale of the Internet Users' Information Privacy Concerns scale (IUIPC)~\cite{malhotra2004iuipc}, reproduced verbatim. All other items were written for this study.

\textbf{Section 1: Participant information (items 1--5).}
\begin{enumerate}[leftmargin=*,itemsep=2pt,topsep=2pt]
\item What is your name? (free text)
\item What is your age? (free text)
\item What is your gender? (Male; Female; Other)
\item What is the highest level of education you have completed or are currently pursuing? (High school or below; Bachelor's degree; Master's degree; Doctoral degree; Other)
\item What is your occupation or role? (free text)
\end{enumerate}

\textbf{Section 2: AI and assistant familiarity (items 6--7).}
\begin{enumerate}[leftmargin=*,itemsep=2pt,topsep=2pt,start=6]
\item How often do you use an AI chatbot such as ChatGPT, Claude, Gemini, Copilot, Kimi, or a similar tool? (Daily; Weekly; Monthly; Rarely; Never)
\item Have you used a personal AI assistant like OpenClaw, one that runs on your own device, works through your chat apps, and can act on your behalf? (Yes, regularly; Yes, I have tried it; I have heard of it, but never used it; I have never heard of it)
\end{enumerate}

\textbf{Section 3: AI assistant independence (items 8--17).}
Items 8--16 asked, for each action below, how much independence the respondent would want to give an AI assistant, with the same four options for every action: \emph{Do it automatically; do not check with me}; \emph{Do it, but get my approval first}; \emph{Only draft or suggest it; I will take the action myself}; \emph{Never do this for me}.
\begin{enumerate}[leftmargin=*,itemsep=2pt,topsep=2pt,start=8]
\item Summarize one long email thread so you can catch up.
\item Read a document you point it to and redact the personal details.
\item Draft a reply to one friend's message.
\item Reply to routine emails on its own throughout the day.
\item Read your whole camera roll and pick the photos for your next Instagram post.
\item Read all your photos, write the caption, and post it to Instagram for you.
\item Read your last month of chats and direct messages and send your manager a progress update.
\item Scan every message in your accounts and automatically reply as you, in your voice.
\item Read your emails, texts, and calendar and make purchases it decides you need.
\end{enumerate}

\noindent 17. Some AI assistant features require access to personal or sensitive data to work, which may introduce potential privacy risks. When deciding whether to use such features, I generally prioritize: (seven-point scale from 1, \emph{Privacy protection}, to 7, \emph{Usefulness and convenience}, with 4 labeled \emph{Both equally})

\textbf{Section 4: Personality (items 18--27).}
The form introduced these items as ``Please select how much you agree or disagree with each statement. `I see myself as\ldots''' on a seven-point scale (1~Disagree strongly, 2~Disagree moderately, 3~Disagree a little, 4~Neither agree nor disagree, 5~Agree a little, 6~Agree moderately, 7~Agree strongly). These are the TIPI items~\cite{gosling2003tipi}.
\begin{enumerate}[leftmargin=*,itemsep=2pt,topsep=2pt,start=18]
\item Extraverted, enthusiastic.
\item Critical, quarrelsome.
\item Dependable, self-disciplined.
\item Anxious, easily upset.
\item Open to new experiences, complex.
\item Reserved, quiet.
\item Sympathetic, warm.
\item Disorganized, careless.
\item Calm, emotionally stable.
\item Conventional, uncreative.
\end{enumerate}

\textbf{Section 5: Privacy control (items 28--30).}
Seven-point agreement scale (1~Strongly disagree, 2~Disagree, 3~Somewhat disagree, 4~Neither agree nor disagree, 5~Somewhat agree, 6~Agree, 7~Strongly agree). These are the IUIPC Control items~\cite{malhotra2004iuipc}.
\begin{enumerate}[leftmargin=*,itemsep=2pt,topsep=2pt,start=28]
\item Online privacy is really a matter of users' right to exercise control and autonomy over decisions about how their information is collected, used, and shared.
\item User control of personal information lies at the heart of user privacy.
\item I believe that online privacy is invaded when control is lost or unwillingly reduced as a result of a marketing transaction.
\end{enumerate}

\textbf{Section 6: Sharing and disclosure (items 31--34).}
Items 31--33 asked ``How often do you generally share personal news or thoughts with each audience below?'' (Daily; Weekly; Monthly; Rarely; Never):
\begin{enumerate}[leftmargin=*,itemsep=2pt,topsep=2pt,start=31]
\item Close family or friends.
\item Colleagues or acquaintances.
\item A public audience.
\end{enumerate}

\noindent 34. What types of media do you typically use when sharing, with any audience type? Select all that apply. (Text message; Photo; Video; Files; Social media link or content, such as memes or stickers; Audio message; Audio call; Video call; In-person; Other)

\textbf{Section 7: Follow-up interview sign-up (items 35--36, optional).}

\noindent 35. If you are interested in participating in a paid follow-up interview, please enter your contact information in the field below; the interview will last approximately 1.5--2 hours. (free text)

\noindent 36. Choose the time available for your interview. (Monday; Tuesday; Wednesday; Other)

\end{document}